\documentclass[ aps, prl, reprint, amsmath, amssymb ]{revtex4-2}
\newif\ifletteronly
\newif\ifsupplementonly
\edef\thisjobname{\jobname}
\edef\letterjobname{\detokenize{letter}}
\edef\supplementjobname{\detokenize{supplement}}
\ifx\thisjobname\letterjobname \letteronlytrue \fi
\ifx\thisjobname\supplementjobname \supplementonlytrue \fi
\newcommand{\closeletter}{\end{document}}
\usepackage{graphicx,amsmath,mathtools,amsfonts,amssymb,booktabs,microtype,color}
\usepackage{soul}
\usepackage{comment}
\usepackage{newtxtext} \usepackage[upint]{newtxmath} \usepackage{bm}
\ifsupplementonly \usepackage{xr-hyper} \fi
\usepackage[colorlinks=true,linkcolor=blue,citecolor=blue,urlcolor=blue]{hyperref}
\ifsupplementonly  \hypersetup{filecolor=black} \fi
\newcommand{\iw}{i\omega\mu_0}
\newcommand{\HH}{\mathcal H_\Delta}
\newcommand{\VV}{\mathcal V}
\newcommand{\DD}{\mathcal D}
\newcommand{\nh}{\mathrm{nh}}
\newcommand{\qac}{q_{\rm ac}}
\allowdisplaybreaks
\definecolor{Red}{rgb}{1,0,0}
\definecolor{Blue}{rgb}{0.5,0,0.9}
\definecolor{Green}{rgb}{0,0.5,0}
\definecolor{Magenta}{rgb}{1,0,0.56}
\definecolor{Orange}{rgb}{1,0.64,0}

\DeclareRobustCommand{\karl}[1]{\textcolor{Blue}{{#1}}}
\newcommand{\kcomment}[1]{\textcolor{Blue}{\textbf{[COMMENT K: #1]}}}
\newcommand{\kst}[1]{\karl{\setstcolor{Blue}\st{#1}}}

\DeclareRobustCommand{\jacob}[1]{\textcolor{red}{{#1}}}
\newcommand{\jcomment}[1]{\textcolor{red}{\textbf{[COMMENT JA: #1]}}}
\newcommand{\jst}[1]{\jacob{\setstcolor{red}\st{#1}}}
\soulregister\karl1 \soulregister\jacob1 \soulregister\ref7 \soulregister\eqref7

\ifdefined\hidemarkup
  \DeclareRobustCommand{\karl}[1]{#1}
  \DeclareRobustCommand{\jacob}[1]{#1}
  \renewcommand{\kst}[1]{\ifhmode\unskip\fi}
  \renewcommand{\jst}[1]{\ifhmode\unskip\fi}
  \renewcommand{\kcomment}[1]{\ifhmode\unskip\fi}
  \renewcommand{\jcomment}[1]{\ifhmode\unskip\fi}
\fi

\begin{document}

\title{\ifsupplementonly Supplemental Material: \fi Higgs-Mediated Pinning of Electromagnetic Modes to the Pair-Breaking Edge}
\author{Karl Bergson Hallberg}
\email[Corresponding author: ]{karl.b.hallberg@ntnu.no}
%\affiliation{Center for Quantum Spintronics, Department of Physics, Norwegian \\ University of Science and Technology, NO-7491 Trondheim, Norway}
\author{Jacob Linder}
\affiliation{Center for Quantum Spintronics, Department of Physics, Norwegian \\ University of Science and Technology, NO-7491 Trondheim, Norway}\date{\today}

\ifsupplementonly\else
\begin{abstract}
A dc supercurrent lowers the onset of the quasiparticle continuum of a superconductor, ordinarily exposing nearby resonances to pair-breaking losses. In contrast, we predict that electromagnetic modes supported by superconducting screening can follow the descending continuum edge while remaining weakly damped. The mechanism arises because the same supercurrent that lowers the edge also activates the superconducting Higgs response, whose reactive contribution to the screening currents pulls the resonance towards the moving threshold. These two effects share a common depairing scale, yielding a nearly current-independent resonance equation governed by a single parameter measuring the mode's sensitivity to superconducting screening. 
We show that this occurs for photons, zero-field magnons, and magnon polaritons, providing a general mechanism for current-controlled collective excitations in superconducting structures.
\end{abstract}

\maketitle

A superconducting condensate responds to an electromagnetic field in two ways.
Its phase stiffness screens the field while its amplitude can oscillate at the
pair-breaking threshold $2\Delta$, with $\Delta$ the gap, which is the amplitude
or Higgs mode. Without a condensate flow, a weak field does not drive the
amplitude. A dc supercurrent changes this, since the field then couples to the
amplitude through the product of the dc and the ac condensate
momentum~\cite{Ovchinnikov1970,Moor2017}. The absorption that results near the
threshold was worked out early~\cite{OI1978}, has been observed in
current-carrying films~\cite{Nakamura2019,Marian2025}, and has been analysed in
detail since then~\cite{Kubo2024,Kubo2025,Polkin2026}. The same current breaks pairs
and lowers the threshold below $2\Delta$. So far, both effects have been studied
in the response of the film itself.

Here we instead ask what they do to an electromagnetic mode that the superconducting film supports. In fact, many modes owe their
frequency to superconducting screening. The photon of a superconducting stripline
is slowed by the screening currents in its electrodes~\cite{Swihart1961}. A
ferromagnetic film between two superconductors has a magnon gap at zero applied
field, because the screening currents act back on the precessing
magnetisation~\cite{Silaev2022}. We find that a dc supercurrent acts on such a mode twice.
First, it breaks pairs and lowers the edge $2E_g$ of the quasiparticle
continuum. We take the mode, at zero current, to lie just below $2\Delta$, so
that the descending edge reaches its frequency. Second, it makes the gap
amplitude respond linearly to the ac screening currents that set the mode
frequency. The driven amplitude in turn modifies the ac currents, which shifts the
mode. This differs from the hybridisation of the
amplitude mode with a cavity photon~\cite{Raines2020} or an LC
resonator~\cite{Lu2023}, whose frequency the cavity or the circuit fixes. Here
the continuum moves and the coupling grows together.

As a result, we show that a mode which owes a substantial part of its frequency to the
screening follows the descending threshold, even for a photon with no magnet in the
structure. The amplitude response holds the resonance close to the threshold, where
the absorption remains weak even inside the pair continuum, so the resonance is
pinned to the pair-breaking edge. The threshold and the coupling share one
energy scale, which makes the resonance condition nearly independent of the
current. A single parameter then controls the tracking, namely the sensitivity of the mode's
frequency to the screening. This opens a route to current-controlled collective excitations.
%======================================================================
\begin{figure}[t]
  \centering
  \includegraphics[width=\columnwidth]{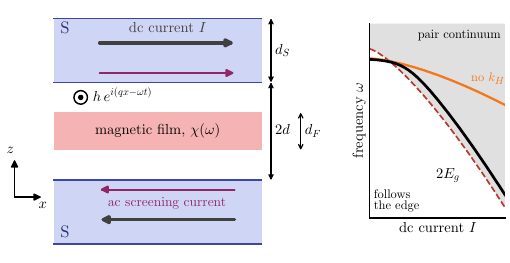}
    \caption{Left: proposed experimental setup. Two superconducting electrodes S (blue) carry
  opposite dc currents along $x$ and enclose an insulating layer (white), which
  may contain a magnetic film (pink). The mode has a magnetic field $h$ along
  $y$ between the electrodes and is screened by ac currents in them (purple).
  Right: sketch of our main result. As the dc current grows, the resonance line
  (black) follows the descending pair threshold $2E_g$ (red, dashed). Without
  the amplitude contribution $k_H$ (orange) the threshold overtakes the line.}
  \label{fig:sketch}
\end{figure}

\textit{A mode between two superconductors.}---Two superconducting electrodes of
thickness $d_S$ enclose an insulating layer (Fig.~\ref{fig:sketch}), with $z$
normal to the layers. The enclosed layer may contain a magnetic film of
thickness $d_F$ and in-plane susceptibility $\chi(\omega)$. The inner faces of
the electrodes are a distance $2d$ apart. The electrodes carry opposite dc
supercurrents along $x$, whose field is confined between them. The mode has the
magnetic field $h_y$ and the electric field $E\coloneqq E_x$, and it
varies as $e^{i(qx-\omega t)}$ with in-plane wave vector $q$, frequency $\omega$
and time $t$. Its screening currents flow along $x$ as well, in opposite
directions in the two electrodes. The dc currents are the static limit of the
same current pattern. Below, current without qualification means the dc
supercurrent. We set $\hbar=k_B=1$. Each electrode carries the ac current density
$J=\sigma E$. We write its conductivity as
\begin{equation}\label{eq:kdef}
  \sigma=\frac{i\,k}{\omega\mu_0\lambda_0^2} ,
\end{equation}
with $\mu_0$ the vacuum permeability, $\lambda_0$ the penetration depth at
zero current and zero temperature, and $k(\omega)$ the dimensionless kernel of
the superconducting response. London's equation is the case $k=1$.

The field between the electrodes does not depend on $z$, and we denote it
by $h$. In an electrode it is
screened, and on the inner face the electric field is proportional to $h$,
\begin{equation}\label{eq:outer}
  E=\mp\iw\Lambda_Sh,\qquad
  \Lambda_S=\frac{\lambda_0}{\sqrt k}\coth\frac{\sqrt k\,d_S}{\lambda_0} ,
\end{equation}
with $-$ for the upper electrode and $+$ for the lower one. The second form
holds for a kernel that does not depend on depth, with the root
${\rm Re}\sqrt k>0$. The screening length $\Lambda_S$ is all that the mode knows
about the electrode. Faraday's law integrated across the enclosed layer
(App.~\ref{em:edge}) shows that the modes are the zeros of
\begin{equation}\label{eq:den}
  \DD(\omega)\coloneqq \Lambda_S(\omega)+d\,\Big(1-\frac{\bar c^2q^2}{\omega^2}\Big)+\frac{d_F}2\,\chi(\omega) ,
\end{equation}
where $\bar c$ is the speed of light in the enclosed layer. The term with $q$ is
the displacement current.

Two limits of Eq.~\eqref{eq:den} give modes that owe their whole frequency to
the screening. We write $\omega_0$ for the frequency of such a mode with the
contribution of the gap amplitude to the kernel left out. That contribution is
introduced below and vanishes without current. The first limit is a structure without
a magnetic film, $\chi=0$, at finite $q$. Its mode is the Swihart photon,
\begin{equation}\label{eq:photon}
  \omega_0^2=\bar c^2q^2\,\frac{d}{d+\Lambda_S} .
\end{equation}
The second is a structure with a ferromagnetic film at zero applied field, at $q=0$.
The film has $\chi=-\omega_M^2/\omega^2$, with
$\omega_M\coloneqq \gamma\mu_0M_s$, $M_s$ its saturation magnetisation and
$\gamma$ the gyromagnetic ratio. Its mode is the magnon of
Ref.~\cite{Silaev2022},
\begin{equation}\label{eq:magnon}
  \omega_0^2=N\omega_M^2,\qquad N\coloneqq \frac{d_F}{2(d+\Lambda_S)} .
\end{equation}
For $q\neq0$ and $\chi\neq0$, the field of the photon drives the
magnetisation, which acts back on the field and hybridises the photon and magnon
into polaritons.

\textit{The superconductor with a dc current.}---The electrodes are dirty
superconductors with diffusion constant $D$. A dc supercurrent means a
condensate momentum $Q_0\coloneqq \partial_x\varphi-2eA_x$, with $\varphi$ the
phase of the gap, $e$ the electron charge and $A_x$ the vector potential. It
breaks pairs at the rate $\Gamma\coloneqq DQ_0^2/2$, in the same way as magnetic
impurities~\cite{AG1961,Maki1964,Anthore2003}. We write $\zeta\coloneqq
\Gamma/\Delta$. Weak pair breaking lowers the gap $\Delta$ below its value
$\Delta_{00}$ at zero current and zero temperature by a relative amount of order
$\zeta$ only. It lowers the spectral gap $E_g$, the smallest quasiparticle
energy, much more~\cite{AG1961},
\begin{equation}\label{eq:Eg}
  E_g=\Delta(1-\zeta^{2/3})^{3/2}\simeq\Delta-\tfrac32s,\qquad s\coloneqq \Delta\zeta^{2/3} .
\end{equation}
We call $s$ the depairing scale. The pair threshold $2E_g$, the pair-breaking
edge, lies about $3s$ below $2\Delta$.

The current response to the ac field has two parts. The first is
evaluated with the gap amplitude held fixed and includes both condensate and
quasiparticle currents. Its kernel is $k_{\rm nh}$, where ``nh'' indicates that
the amplitude (or Higgs) response is excluded. The second arises because the ac
field also changes the gap by $\delta\Delta$. Linearising the Usadel equation
and the gap equation (App.~\ref{em:kernel}) gives
\begin{equation}\label{eq:kernel}
  k=k_\nh+k_H,\qquad k_H=-\frac{2\Gamma}{\pi\Delta_{00}}\,\frac{\VV^2}{\HH} .
\end{equation}
Here $1/\HH(\omega)$ is the response of the amplitude to a source that
acts on the gap alone, and the dimensionless $\VV(\omega)$ couples the amplitude
to the ac current. The ac momentum drives the amplitude through $\Gamma\VV$, and the
oscillating amplitude produces an ac current through $\VV$ again, so $\VV$
enters squared. Both are sums over Matsubara frequencies, Eqs.~\eqref{eq:emH}
and \eqref{eq:emV}. The contribution $k_H$ is proportional to
$\Gamma\propto Q_0^2$.

Away from the threshold, $k_H$ is of order $\zeta$ and small. Near the threshold
it is enhanced. Without current, $\HH$ vanishes at $2\Delta$ as
$\frac\pi2\sqrt{(2\Delta-\omega)/\Delta}$ (Supplemental
Material~\cite{SM}), which is the
amplitude mode of the superconductor~\cite{Moor2017}. The current smooths this
zero over the scale $s$, so that near the threshold
$\HH\sim\zeta^{1/3}$ and $k_H\sim\zeta^{2/3}$.
This counting holds for $\zeta\to0$ up to factors of
$\ln(1/\zeta)$~\cite{SM}, in agreement with Ref.~\cite{OI1978}. With the frequency
measured from the threshold in units of the depairing scale,
\begin{equation}\label{eq:scaling}
  k_H\simeq\zeta^{2/3}F(Y),\qquad Y\coloneqq \frac{\omega-2E_g}s .
\end{equation}
We compute $F$ numerically from the sums of
App.~\ref{em:kernel}~\cite{SM}. Its shape hardly depends on the current
[Fig.~\ref{fig:edge}(b)].
Around the threshold ${\rm Re}\,F$ is negative. It falls steeply to a deep
minimum between one and two depairing scales above the threshold. The absorptive
part $-{\rm Im}\,F$ vanishes below the threshold and rises only gradually above
it, because the density of states of each of the two quasiparticles has a soft
onset at the lowered edge.

%======================================================================
\begin{figure*}[t]
  \centering
  \includegraphics[width=0.92\textwidth]{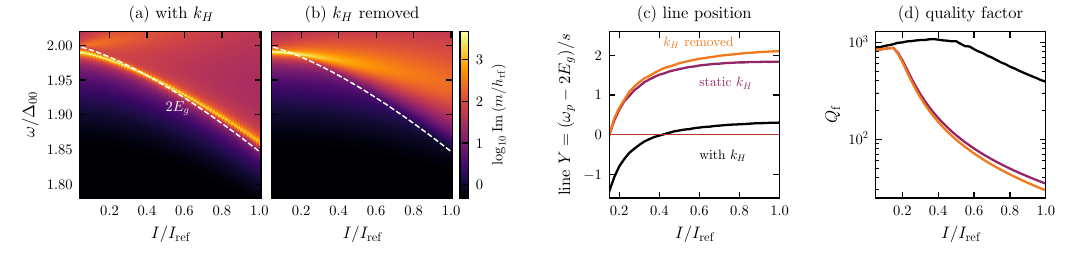}
  \caption{Current sweep for a zero-field ferromagnet between two
  superconductors with a uniform dc current density in the electrodes. (a), (b)
  Magnetic absorption  ${\rm Im}\,(m/h_{\rm rf})$ with the full kernel and with
  $k_H$ removed, respectively, on a common scale. Dashed, the pair threshold $2E_g$. (c) 
  Position $Y$ of the line relative to the threshold, in units of the depairing
  scale. Black, full kernel. Orange, $k_H$ removed. Purple, $k_H$ replaced by
  its zero-frequency value. Red, the threshold. (d) Quality factor $Q_{\rm f}$
  of the resonance line.}
  \label{fig:sweep}
\end{figure*}

\textit{A resonance line that follows the edge.}---We first take the zero-field
ferromagnet of Eq.~\eqref{eq:magnon} and, as an idealised reference, a dc
current density that is uniform across each electrode. The electrodes have
$d_S=\lambda_0$, and the thickness of the magnet puts the magnon just below
$2\Delta$ at zero current (App.~\ref{em:device}). The dc current $I$ in each
electrode is varied up to $I_{\rm ref}$, corresponding to a pair-breaking rate $\Gamma=0.01\,\Delta_{00}$. This is
about a third of the depairing current, the largest supercurrent the electrode
can carry. We plot the magnetic absorption ${\rm Im}\,(m/h_{\rm rf})$,
with $m$ the magnetisation that a driving field $h_{\rm rf}$ on the magnet
induces, Eq.~\eqref{eq:emmh}. The absorption resonance line sits at $\omega_p$ with full width
$\delta\omega_p$ at half maximum, and $Q_{\rm f}\coloneqq
\omega_p/\delta\omega_p$. Its position is $Y=(\omega_p-2E_g)/s$.

As the current grows, the threshold descends through the magnon
[Fig.~\ref{fig:sweep}(a) and (c)]. Without the amplitude contribution the line
moves by about a third of the displacement of the threshold
[Fig.~\ref{fig:sweep}(b)], because the depairing weakens the screening. The
threshold passes beneath it, and inside the pair continuum the line broadens. Instead, with the amplitude contribution the line moves down with the threshold
[Fig.~\ref{fig:sweep}(a) and (c)]. It covers more than four fifths of the
displacement of the threshold. Once the threshold has come down to it, the line
stays within a third of a depairing scale of the edge. It also stays narrow. At $I_{\rm ref}$, its quality factor is more than ten
times that of the line without $k_H$ [Fig.~\ref{fig:sweep}(d)].

Without $k_H$, a magnon tuned to the frequency of the tracked line is about as
narrow, because the absorption just above the threshold is weak in any
case~\cite{SM}. The signature is therefore not a narrow line but one that
stays attached to the edge while the current moves the edge or the magnet is
tuned. Moreover, the effect is dynamical. Replacing $k_H$ by its zero-frequency value retains the
slow change of the gap with the current, but removes the resonance of the
amplitude. The line then behaves as if $k_H$ were absent~\cite{SM}.

%======================================================================
\begin{figure*}[t]
  \centering
  \includegraphics[width=0.92\textwidth]{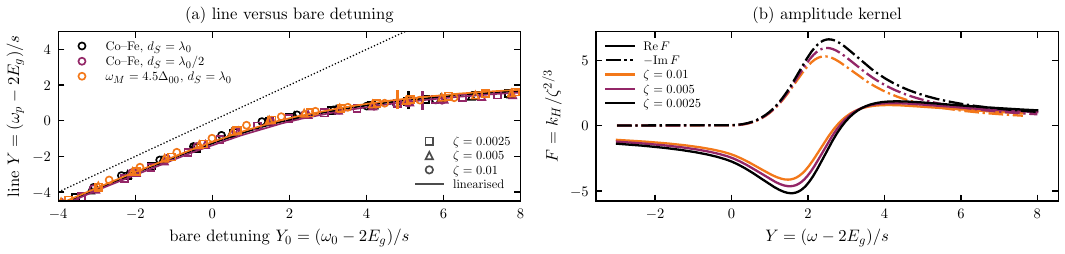}
  \caption{The resonance in units of the depairing scale, for a uniform current.
  (a) Position $Y$ of the line versus the detuning $Y_0$ of the mode without
  $k_H$, for the currents $\zeta=0.0025$, $0.005$ and $0.01$ and the three
    devices of the legend (App.~\ref{em:device}). Symbols, full solutions. Lines, Eq.~\eqref{eq:edge} with
  $\nu$ computed for each device. Ticks, where the real part of
  Eq.~\eqref{eq:edge} loses its solution near the edge. Dotted, $Y=Y_0$. (b) The
  amplitude kernel $F=k_H/\zeta^{2/3}$ near the threshold, for the same
  currents.}
  \label{fig:edge}
\end{figure*}

\begin{figure*}[t]
  \centering
  \includegraphics[width=0.92\textwidth]{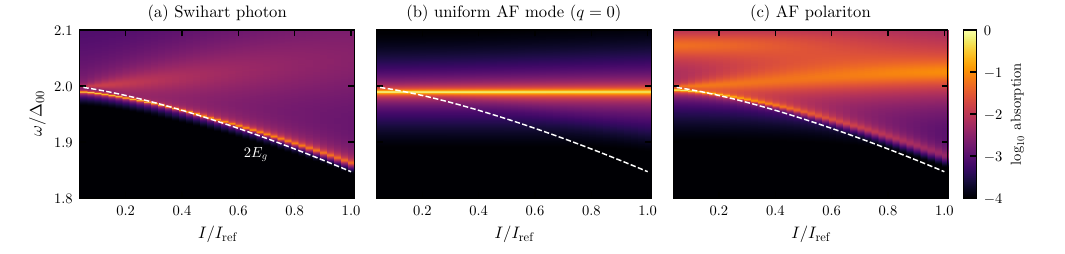}
  \caption{Current sweeps for three other modes, each starting just below
  $2\Delta$, with the full kernel and a uniform dc current density. Dashed, the
  pair threshold $2E_g$. (a) The photon of the empty structure. (b) The uniform mode
  of an antiferromagnet between the electrodes, $q=0$. (c) The lower polariton
  of an antiferromagnet whose resonance coincides with the photon. Each panel
  shows the logarithm of the absorption, normalised to its maximum, from
    Eq.~\eqref{eq:emGph} in (a) and Eq.~\eqref{eq:emmq} in (b) and (c).}
  \label{fig:modes}
\end{figure*}

\textit{Why the line follows the edge.}---The reason is a cancellation
between two effects of the current: the pull of the amplitude on the mode and
the displacement of the threshold. Both grow with the current as $\zeta^{2/3}$,
so in units of $s$ the resonance condition becomes an equation from which the
current almost drops out. The steep reactive part ${\rm Re}\,F$ then holds the mode
near the threshold, and the late onset of the absorption keeps it narrow. 

The derivation uses only that the mode is a zero of $\DD$. Recall that $\omega_0$ is the frequency of the mode with $k_H$ removed, the bare
mode. Let $\DD_\nh$ be its denominator. Linearise the condition $\DD=0$ in
$\omega-\omega_0$ and in $k_H$, taken as a uniform change of the kernel, and
insert the scaling form, Eq.~\eqref{eq:scaling}. The factor $\zeta^{2/3}$ of
$k_H$ then cancels against that of $s$ (App.~\ref{em:edge}), and
\begin{gather}
  Y-Y_0=\nu\,F(Y),\qquad Y_0\coloneqq \frac{\omega_0-2E_g}s ,\label{eq:edge}\\
  \nu\coloneqq -\frac{\partial\Lambda_S/\partial k}{\Delta\,\partial_\omega\DD_\nh}=\frac1\Delta\,\frac{\partial\omega_0}{\partial k} .\label{eq:nu}
\end{gather}
The number $\nu$ is the shift of the bare mode per unit change of the kernel, in
units of the gap. It measures how much of the mode's frequency is owed to the
superconductor. Both derivatives are taken at $\omega_0$ with the real parts of
$k_\nh$ and $\DD_\nh$, so $\nu$ is real. The line sits at the real solution of
$Y-Y_0=\nu\,{\rm Re}\,F(Y)$, and ${\rm Im}\,F$ sets its width. As the current grows, $2E_g$ descends and $Y_0$ grows, so sweeping the
current moves the bare mode through a nearly fixed function $F$.

The solution $Y$ is the position of the line in Fig.~\ref{fig:sweep}(c), and
$Y_0$ is the position of the line without $k_H$. Since ${\rm Re}\,F$ is
negative, the line lies below the bare mode. A bare mode that the threshold has
passed, $Y_0>0$, is pulled back towards the threshold by $\nu|{\rm Re}\,F|$
depairing scales. With $|{\rm Re}\,F|$ rising from about two at the threshold to
four or five at its minimum, a $\nu$ of order one holds the line within a depairing scale of the edge over a
wide range of $Y_0$. So $\omega_p-2E_g=sY$ stays of order $s$ while $2E_g$
moves, and the line moves with the edge. The line sits where ${\rm Re}\,F$ falls steeply, so $Y$ changes much less
than $Y_0$ (App.~\ref{em:edge}). The line stays narrow because of where it is
held.
The absorption rises only gradually, so close to the threshold it is still weak,
while the reactive pull is already strong. As $Y_0$ grows further
the line climbs towards the minimum of ${\rm Re}\,F$ and broadens gradually.

In Fig.~\ref{fig:edge}(a), full numerical solutions for three devices and three currents nearly
collapse onto one curve, in very good agreement with Eq.~\eqref{eq:edge}. The agreement is better than the first-order derivation
guarantees, since near the threshold $k_H$ reaches a sizeable fraction of
$k_\nh$.

%======================================================================
\textit{Which modes follow the pair-breaking edge.}---Any mode between the electrodes obeys
Eq.~\eqref{eq:edge} with its own $\nu$, which decides whether the mode follows
the edge. For the photon of Eq.~\eqref{eq:photon} and the zero-field magnon of
Eq.~\eqref{eq:magnon}, $\omega_0^2$ is proportional to $1/(d+\Lambda_S)$.
Neglecting the frequency dependence of $\Lambda_S$, Eq.~\eqref{eq:nu} gives for
both
\begin{equation}\label{eq:nusize}
  \nu=\frac{\omega_0}{2\Delta}\,\frac{|\partial\Lambda_S/\partial k|}{d+\Lambda_S} .
\end{equation}
By Eq.~\eqref{eq:emdLamuniform},
$|\partial\Lambda_S/\partial k|$ lies between $\Lambda_S/2k$ for thick
electrodes and $\Lambda_S/k$ for thin ones. For $\omega_0\simeq2\Delta$ and
screening lengths that are not small against $d$, $\nu$ is therefore of order
one. With the full kernels it lies between $0.8$ and $0.95$ for the devices of
Fig.~\ref{fig:edge}. On the other hand, a mode with a stiffness of its own has a smaller $\nu$. The uniform mode of an
antiferromagnet with resonance frequency $\omega_A$ and static transverse
susceptibility $\chi_\perp$ has $\omega_0^2=\omega_A^2(1+N\chi_\perp)$ between
the electrodes. Its $\nu$ is smaller than that of Eq.~\eqref{eq:nusize} by a
factor of order $\chi_\perp$, which is of order $10^{-2}$. At finite $q$ the
antiferromagnet hybridises with the photon~\cite{Gordeeva2026}, and the
polariton inherits a share of the photon's $\nu$.

Figure~\ref{fig:modes} confirms this ranking. The photon follows the edge
without any magnet, as closely as the magnon of Fig.~\ref{fig:sweep}. The
uniform antiferromagnetic mode ignores the edge. The lower polariton follows the
edge almost as well as the photon. Without $k_H$ the photon and the polariton
cross the edge and broaden~\cite{SM}. The tracking is thus a
property of the superconductor and of the electrodynamics of the structure. A magnet
gives the tracked line a magnetic signature, strongly for the zero-field
ferromagnet and through the photon for the antiferromagnet.

%======================================================================
\textit{Depth dependence.}---A uniform current is exact only for
electrodes thin against $\lambda_0$. In a thicker electrode the dc current is
screened like the ac field and decays from the inner face, so the pair-breaking
rate varies with depth. The mode weighs each depth by the square of its ac
screening profile, which decays in the same way, so the most strongly depaired
inner layers dominate. For electrodes of thickness $\lambda_0$ the line still
follows the edge, about one depairing scale above the threshold of the inner
face when each depth is treated as locally uniform. A finite coherence length
couples the depths. The spatial coupling raises the pair threshold above its local value at the inner face, bringing the resonance closer to the threshold and reducing its linewidth (App.~\ref{em:device}). Much
thicker electrodes smear the edge by more than the distance of the line from it,
and the effect is lost. 

\textit{Practical requirements.}---The zero-field magnon lies at a few tens of GHz,
so the pair threshold must lie there as well. This calls for a low-gap
superconductor and a magnet of large magnetisation and low damping, such as
titanium~\cite{Marian2025} and Co--Fe~\cite{Flacke2019,Schoen2016}, respectively. A photon or
a polariton can be matched to a larger gap through its wave vector. The
threshold must be sharp on the scale $s$, and at $q=0$ the superconducting electrodes must close
into a loop around the magnet (App.~\ref{em:device}).

\textit{Conclusion.}---These findings reveal how the amplitude response of the superconductor can reshape the dynamics of otherwise distinct collective excitations. Rather than simply broadening as the quasiparticle continuum approaches, screening-dependent resonances can remain sharp while shifting substantially in frequency. Superconducting pair breaking thus becomes a resource for controlling collective excitations, rather than merely a source of dissipation.
\begin{acknowledgments}
\textit{Acknowledgments}.---C. Ciccarelli is thanked for useful discussions. This
work was supported by the Research Council of Norway
through Grant No. 353894 and its Centres of Excellence
funding scheme Grant No. 262633 “QuSpin.” Support from
Sigma2 - the National Infrastructure for High Performance
Computing and Data Storage in Norway, project NN9577K, is
acknowledged.
\end{acknowledgments}

\bibliographystyle{apsrev4-2} \bibliography{refs}

\clearpage
\onecolumngrid
\begin{center}\textbf{END MATTER}\end{center}
\twocolumngrid
\appendix

\begin{figure*}[t]
  \centering
  \includegraphics[width=0.8\textwidth]{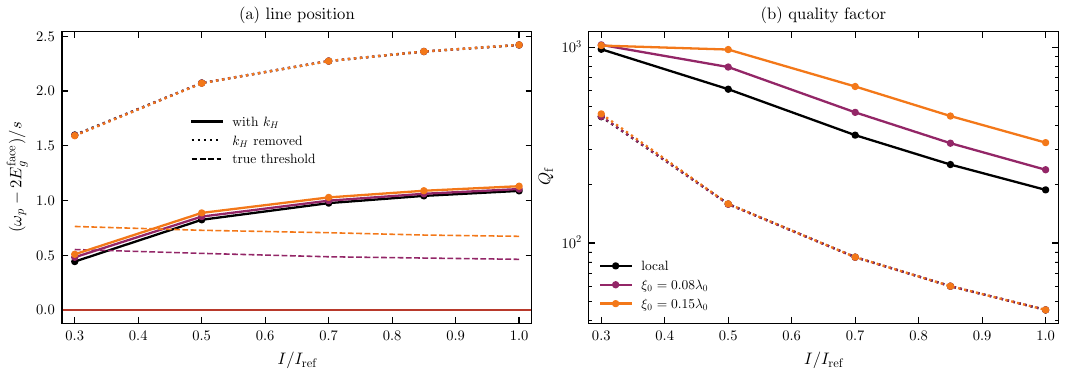}
  \caption{The current sweep of the magnon mode of Fig.~\ref{fig:sweep} for the screened
  profile of Eq.~\eqref{eq:emprofile}, with $d_S=\lambda_0$. Black, the local
  model. Purple, $\xi_0=0.08\lambda_0$. Orange, $\xi_0=0.15\lambda_0$. (a)
  Position of the line relative to the local threshold of the inner face, in
  units of the depairing scale there. Solid, with $k_H$. Dotted, $k_H$ removed.
  Dashed, threshold of the electrode. Red, local threshold of the inner face. (b)
  Quality factor.}
  \label{fig:finiteq}
\end{figure*}

\section{EDGE EQUATION AND MAGNETIC RESPONSE}\label{em:edge}
This appendix sketches the derivation of the edge equation, Eq.~\eqref{eq:edge}, and the
responses shown in the figures. The full derivations are given in the Supplemental Material~\cite{SM}. 

A driving field $h_{\rm rf}$ acts on the magnet in addition to $h$, so
its magnetisation is $m=\chi(h+h_{\rm rf})$. We integrate Faraday's law across
the enclosed layer and use the face relation of Eq.~\eqref{eq:outer}, which
gives
\begin{equation}\label{eq:emdriven}
  \DD h=-\frac{d_F}2\chi h_{\rm rf} .
\end{equation}
Every response of the structure therefore has the zeros of $\DD$ as its poles. Deep
inside each electrode, $E$ vanishes. Faraday's law then ties $h$ to $m$ through
the total ac flux. This flux includes the flux in the screening layers, which
brings $\Lambda_S$ into the mode.

At $q=0$ the law gives $h=-Nm$ and
\begin{equation}\label{eq:emmh}
  \frac m{h_{\rm rf}}=\frac\chi{1+N\chi} .
\end{equation}
At a fixed drive field, the absorbed power is proportional to $\omega$
times its imaginary part, which is the magnetic absorption of
Fig.~\ref{fig:sweep}.
Here $\chi$ includes the Gilbert damping $\alpha$~\cite{Gilbert2004,SM}. At
finite $q$,
\begin{equation}\label{eq:emmq}
  \frac m{h_{\rm rf}}=\frac{\chi}{\DD}\Big[\Lambda_S+d\Big(1-\frac{\bar c^2q^2}{\omega^2}\Big)\Big] .
\end{equation}
The empty structure has no magnetisation to drive. An electromagnetic source of another
kind takes the place of the magnetic drive on the right side of
Eq.~\eqref{eq:emdriven}, so the field responds as $1/\DD$ provided the source does not modify the boundary conditions.
To characterise the Swihart photon, we thus introduce an electromagnetic spectral response $G_\text{ph}$ with the same resonance denominator. Figure~\ref{fig:modes}(a) shows the imaginary part of
\begin{equation}\label{eq:emGph}
  G_{\rm ph}=-\frac{d+\Lambda_{\rm ph}}{\omega^2\DD} ,
\end{equation}
where $\Lambda_{\rm ph}$ is the real part of $\Lambda_S$ at the frequency
$\omega_{\rm ph}$ of the photon at the smallest current. The prefactor makes
$G_{\rm ph}$ equal to $1/(\omega_{\rm ph}^2-\omega^2)$ for a lossless electrode
with a constant kernel, the response of an oscillator~\cite{SM}.

A change $\delta k(z)$ of the kernel changes the screening length by
\begin{equation}\label{eq:emdLam}
  \delta\Lambda_S=-\frac1{\lambda_0^2}\int_0^{d_S}e(z)^2\delta k(z)dz ,
\end{equation}
where $e(z)$ is the profile of the ac screening current, normalised to
$e(0)=\Lambda_S$. A change of the kernel therefore enters with the square of this
profile. For a change that does not depend on the depth,
\begin{equation}\label{eq:emdLamuniform}
  \frac{\partial\Lambda_S}{\partial k}=-\frac{\Lambda_S}{2k}\Big[1+\frac{2\kappa d_S}{\sinh2\kappa d_S}\Big],\qquad
  \kappa=\frac{\sqrt k}{\lambda_0} .
\end{equation}
The bracket is one for a thick electrode and two for a thin electrode.

We write $\DD_\nh$ for the denominator with $k_\nh$ in place of $k$, and
$\omega_0$ for its zero. To first order in $k_H$ and in $\omega-\omega_0$, with
the scaling form of Eq.~\eqref{eq:scaling},
\begin{equation}
  \DD\simeq\partial_\omega\DD_\nh(\omega-\omega_0)+\frac{\partial\Lambda_S}{\partial k}\zeta^{2/3}F(Y) .
\end{equation}
We set this expression to zero and divide by $s\partial_\omega\DD_\nh$, with
$s=\Delta\zeta^{2/3}$. This step removes the factor $\zeta^{2/3}$ and gives
Eq.~\eqref{eq:edge} with the first form of $\nu$. The second form follows from
the derivative of $\DD_\nh(\omega_0)=0$ with respect to a uniform change of
$k$. The derivative of the real part of Eq.~\eqref{eq:edge} with respect to
$Y_0$ gives
\begin{equation}\label{eq:slope}
  \frac{dY}{dY_0}=\frac1{1-\nu{\rm Re}F'(Y)} .
\end{equation}
This slope is small where ${\rm Re}F$ falls steeply.

\section{KERNEL}\label{em:kernel}
This appendix gives the sums for $\HH$ and $\VV$ in Eq.~\eqref{eq:kernel}.
References~\cite{Ovchinnikov1970,OI1978} obtained the response of a dirty
superconductor with a dc current, and Ref.~\cite{Polkin2026} rederived it. We give a detailed
derivation using the present notation in Ref.~\cite{SM}.

The electrodes obey the Usadel equation~\cite{Usadel1970,Belzig1999}. In
this equation, the dc momentum acts as the pair-breaking rate $\Gamma$. The
Matsubara frequency is $\omega_n=\pi T(2n+1)$, with $T$ the temperature. At this
frequency the static Green function is $g=\cos\theta\tau_3+\sin\theta\tau_1$, in
the Pauli matrices $\tau_i$ of electron--hole space. The angle $\theta$ and a
scalar $b$ obey
\begin{gather}
  \omega_n\sin\theta+\Gamma\sin\theta\cos\theta-\Delta\cos\theta=0,\nonumber\\
  b=\frac{\omega_n}{\cos\theta}+\frac\Gamma2 . \label{eq:emstatic}
\end{gather}
After continuation to real energy, the first equation gives the spectral gap of
Eq.~\eqref{eq:Eg}.

The ac field has the bosonic Matsubara frequency $\Omega$. It connects the
frequencies $\omega_n+\Omega$ and $\omega_n$. The static quantities are
$\theta_1$, $b_1$ at the first frequency and $\theta_2$, $b_2$ at the second.
We write
\begin{gather}
  \mathcal S=\sin\theta_1+\sin\theta_2,\qquad P=\cos(\theta_1+\theta_2),\nonumber\\
  c_\Delta=\frac{1+P}{b_1+b_2+\Gamma P} .
\end{gather}
A change $\delta\Delta$ of the gap changes the pair amplitude by
$c_\Delta\delta\Delta$. An ac momentum $\qac$, in units of the dc momentum, acts
like a change of the gap by $-\Gamma\mathcal S\qac$. The gap equation then gives
\begin{gather}
  \HH\delta\Delta=-\Gamma\VV\qac ,\\
  \HH=\pi T\sum_n\Big[\frac{\mathcal S}{2\Delta}-c_\Delta\Big],\label{eq:emH}\\
  \VV=\pi T\sum_n\mathcal Sc_\Delta . \label{eq:emV}
\end{gather}
The current gives $k_H$ of Eq.~\eqref{eq:kernel} together with
\begin{equation}\label{eq:emknh}
  k_\nh=-\frac T{2\Delta_{00}}\sum_n\big[2(P-1)+4\Gamma\mathcal S^2c_\Delta\big] .
\end{equation}
The sums run over all $n$. We continue them to real frequency,
$i\Omega\to\omega+i0^+$, and evaluate them at zero temperature~\cite{SM}.

\section{SCREENED CURRENT AND DEVICE}\label{em:device}
This appendix tests how the resonance of the mode tracks the pair-breaking edge for a screened dc current. It also gives
the parameters of the devices and the requirements on them. We give detailed derivations and
further controls in Ref.~\cite{SM}.

Opposite dc currents in the two electrodes are screened like the ac field. In an electrode of thickness $d_S$, with $z$ the depth below its inner
face, the pair-breaking rate is
\begin{equation}\label{eq:emprofile}
  \Gamma(z)=\Gamma_s\frac{\cosh^2[(d_S-z)/\lambda_0]}{\cosh^2(d_S/\lambda_0)} ,
\end{equation}
where $\Gamma_s$ is its value at the inner face. In the local model, each depth
screens with the kernel of Eq.~\eqref{eq:kernel} at its own $\Gamma(z)$. This
model is the limit of a coherence length $\xi_0=\sqrt{D/\Delta_{00}}$ much
shorter than $\lambda_0$. Figure~\ref{fig:finiteq} shows a sweep over current for $d_S=\lambda_0$. Here $E_g$,
$s$ and $I_{\rm ref}$ are the values at the inner face. The sweeps are labelled by
$I/I_{\rm ref}=(\Gamma/0.01\,\Delta_{00})^{1/2}$ with $\Gamma$ at the inner face. In the local model, the
line follows the threshold of the inner face. The line stays about one
depairing scale above this threshold and covers about three fifths of the
displacement of the threshold. At $I_{\rm ref}$ the quality factor of the line
is four times that of the line without $k_H$.

At finite $\xi_0$, the Usadel equation has a gradient term in depth. This
term couples the inner face to the less depaired layers behind it. The electrode
then has a single threshold for the onset of its two-quasiparticle continuum. For $\xi_0=0.08\lambda_0$ this threshold lies about
half a depairing scale above the local threshold of the inner face. The line keeps its frequency. For currents from $I_{\rm ref}/2$ to
$I_{\rm ref}$ it therefore lies only $0.34s$ to $0.64s$ above the threshold of the
electrode. The electrode also absorbs less near its threshold. At $I_{\rm ref}$ the
line is five times sharper than the line without $k_H$ for
$\xi_0=0.08\lambda_0$, and seven times sharper for $\xi_0=0.15\lambda_0$. The
wave vector of the photon changes the kernel by less than $10^{-5}$ of its
value.

The ferromagnet of Figs.~\ref{fig:sweep} and \ref{fig:finiteq} is between
electrodes with $d_S=\lambda_0$. The electrodes have a gap
$\Delta_{00}/2\pi=10$\,GHz and a penetration depth $\lambda_0$ of about
$0.9\,\mu$m. These values lie within the range found in titanium
films~\cite{Marian2025}. The magnet has $\omega_M=6.7\Delta_{00}$, the
magnetisation of Co$_{25}$Fe$_{75}$~\cite{Flacke2019}. Its damping is
$\alpha=5\times10^{-4}$, the value of Ref.~\cite{Schoen2016}. Its thickness is
$0.37\lambda_0$, with an insulating gap of $0.05\lambda_0$ on each side. One of the other two devices of Fig.~\ref{fig:edge} has
$d_S=\lambda_0/2$, and the other has $\omega_M=4.5\Delta_{00}$. The
antiferromagnet of Fig.~\ref{fig:modes} has $\chi_\perp=0.015$ and fills an
enclosed layer of thickness $d_F=\lambda_0$.

The threshold must be sharp in order for the mode tracking to occur. A spread of the gap or of the dc current
density smears the threshold. If the smearing is more than about half of $s$,
it removes the window between the onset of the pull and the onset of the
absorption. The line sits in this window.

Finally, the field of the dc current tilts the magnetisation of a zero-field
ferromagnet unless a weak in-plane anisotropy holds it. An anisotropy field of
ten millitesla keeps the tilt to a few degrees. This anisotropy lowers $\nu$ by
five percent. We make the magnet thinner by six percent, so that the bare magnon keeps its
frequency. The line then lies about $0.03s$ higher, and its quality factor is
five to eleven percent lower. At $q=0$, connecting the superconducting electrodes at their ends provides a closed path for the oppositely directed screening currents. The same loop can sustain a persistent dc current controlled by the magnetic flux threading it.

\fi

\ifletteronly
\nocite{Kittel1948,KefferKittel1952,Kopnin2001,RDcompanion,MattisBardeen1958,Pearl1964,LO1971,Popadiuk2026}
\clearpage
\expandafter\closeletter
\fi

\ifsupplementonly
\maketitle
\appendix
\else
\clearpage
\onecolumngrid
\begin{center}\textbf{\large Supplemental Material}\end{center}
\twocolumngrid
\fi
\setcounter{section}{0}
\setcounter{figure}{0}
\renewcommand{\appendixname}{Section}
\renewcommand{\thesection}{S\arabic{section}}
\renewcommand{\theequation}{\thesection.\arabic{equation}}
\renewcommand{\thefigure}{S\arabic{figure}}
\renewcommand{\theHsection}{S\arabic{section}}
\renewcommand{\theHequation}{\theHsection.\arabic{equation}}
\renewcommand{\theHfigure}{S\arabic{figure}}

%----------------------------------------------------------------------
\section{ELECTRODYNAMICS OF THE RESONANCE LINE}\label{app:em}
This section derives the face relation, the denominator $\DD$, the change of
$\Lambda_S$ with the kernel, the resonance condition near the threshold, and the
magnetic response. We denote by $h$ the oscillating magnetic field of the mode
in the region between the superconducting electrodes. This field need not
originate from a dynamic magnetisation. Even when the spacer is nonmagnetic, the
electromagnetic field and superconducting screening currents support a
Swihart-like mode. If a magnetic material is present, $h$ additionally drives a
dynamic magnetisation $m=\chi h$, whose back-action modifies the mode equation
and can produce magnon-like or hybrid photon-magnon resonances.

\subsection{Fields}
The layers are normal to $z$. Nothing depends on $y$, and all fields vary as
$e^{i(qx-\omega t)}$, with $q$ the in-plane wave vector and $\omega$ the
frequency. The mode has the magnetic field $h_y$, the electric field components $E=E_x$ and
$E_z$, and the current density $J\coloneqq J_x$ in the electrodes. A magnetic
film contributes the in-plane magnetisation $m\coloneqq m_y$, so that
$B_y=\mu_0(h_y+m)$, with $\mu_0$ the vacuum permeability. The $y$ component of
Faraday's law, $\nabla\times\bm E=i\omega\bm B$, reads
\begin{equation}\label{eq:faraday}
  \partial_zE-iqE_z=\iw(h_y+m) .
\end{equation}
The films are much thinner than the wavelength $2\pi/q$ of the mode. Integrating the field equations
across a thin slab around an interface shows that $E$ and $h_y$ are continuous. We
neglect radiation, so $h_y=0$ outside the stack. Between the electrodes $h_y$
has one value, as shown below. This value is the field $h$ of the mode.

\subsection{A superconducting electrode}
The dc supercurrent enters Maxwell's equations in two ways. Its density
$J_0\propto Q_0(z)$ obeys the static equations and sets the profile of
$\Gamma(z)$ (Sec.~\ref{app:depth}). It does not appear in the equations at
frequency $\omega$, which are linear. Instead, it couples to the ac problem
through the constitutive relation. Namely, the ac current is the linear response
of the electrode around the state with momentum $Q_0$, $J=\sigma E$ with
$k=k_\nh+k_H$ evaluated at the local $\Gamma$. This relation is local in
depth and uses the kernel without a wave vector. Section~\ref{app:finiteq}
examines both approximations. In an electrode, $m=0$, and the
term with $E_z$ is smaller than $\partial_zE$ by a factor of order
$(q\lambda_0)^2$, which we neglect. The displacement current is negligible
against the ac supercurrent. Faraday's law then says that
$\partial_zE$ is $\iw$ times the magnetic field $h_y$ in the electrode. The $x$
component of Amp\`ere's law says that the $z$ derivative of this field is
$-J=-\sigma E$.
The conductivity is $\sigma=ik/\omega\mu_0\lambda_0^2$, Eq.~\eqref{eq:kdef},
with $k$ the kernel and $\lambda_0$ the penetration depth at zero current and
zero temperature. Differentiating Faraday's law and inserting Amp\`ere's
law gives
\begin{equation}
  \partial_z^2E=-\iw\sigma E=\frac k{\lambda_0^2}\,E .
\end{equation}
Take the upper electrode, of thickness $d_S$, and measure $z$ from its inner
face, so that it occupies $0<z<d_S$. The field $h_y$ is continuous, so at the
inner face it equals $h$, and $\partial_zE=\iw h$ there. At the outer face it
vanishes, so $\partial_zE=0$. The
equation and both conditions are linear, so we may factor out the field amplitude $h$ at the inner face and introduce a normalised screening profile $e(z)$:
\begin{equation}
  E(z)=-\iw\,h\,e(z) ,
\end{equation}
where the profile $e(z)$ solves
\begin{equation}\label{eq:eeq}
  \partial_z^2e=\frac k{\lambda_0^2}\,e,\qquad \partial_ze(0)=-1,\qquad \partial_ze(d_S)=0 .
\end{equation}
The profile has the dimension of a length. Since $J=\sigma E$, it is the profile
of the ac screening current. Its value at the inner face is the screening
length,
\begin{equation}
  \Lambda_S=e(0) ,
\end{equation}
which gives the first of Eqs.~\eqref{eq:outer}. The lower electrode is the
mirror image and has the opposite sign. For a kernel that does not depend on
depth,
\begin{gather}
  e(z)=\frac{\cosh[\kappa(d_S-z)]}{\kappa\sinh\kappa d_S},\qquad \kappa\coloneqq \frac{\sqrt k}{\lambda_0},\label{eq:eprofile}\\
  \Lambda_S=\frac{\coth\kappa d_S}{\kappa} , \label{eq:euniform}
\end{gather}
with ${\rm Re}\,\kappa>0$.

\subsection{The enclosed layer}
The enclosed layer is an insulator with permittivity $\varepsilon$, and $\bar
c\coloneqq 1/\sqrt{\mu_0\varepsilon}$. The $x$ and $z$ components of Amp\`ere's
law with the displacement current are
\begin{equation}
  \partial_zh_y=i\omega\varepsilon E,\qquad qh_y=-\omega\varepsilon E_z .
\end{equation}
By the first, $h_y$ changes across the layer by a relative amount of order
$\omega^2\mu_0\varepsilon\Lambda_Sd$, the square of the film thicknesses over
the wavelength. We neglect it, so $h_y$ has one value throughout the layer,
the field $h$ of the mode. The second gives
\begin{equation}
  E_z=-\frac{q}{\omega\varepsilon}\,h .
\end{equation}
Inserting it into Eq.~\eqref{eq:faraday},
\begin{equation}
  \partial_zE=\iw(h+m)-\frac{iq^2}{\omega\varepsilon}\,h .
\end{equation}
Integrate from the inner face of the lower electrode to that of the upper one.
The layer has thickness $2d$, of which $d_F$ is magnetic, so
\begin{equation}\label{eq:across}
  E_{\rm top}-E_{\rm bottom}=\iw\Big[2dh+d_Fm-\frac{\bar c^2q^2}{\omega^2}\,2dh\Big] .
\end{equation}
By Eq.~\eqref{eq:outer} the left side is $-2\iw\Lambda_Sh$. Dividing by $2\iw$
and letting the magnet respond to the field, $m=\chi h$,
\begin{equation}
  \Big[\Lambda_S+d\Big(1-\frac{\bar c^2q^2}{\omega^2}\Big)+\frac{d_F}2\,\chi\Big]h=0 .
\end{equation}
The bracket is $\DD$ of Eq.~\eqref{eq:den}. At $q=0$ this is a flux balance. The
ac flux in the enclosed layer and in the screening layers of the two electrodes
adds up to zero.

\subsection{The magnets}
A ferromagnet with static magnetisation $M_s\hat x$ in an applied field
$H_0\hat x$ obeys the Landau--Lifshitz--Gilbert equation~\cite{Gilbert2004}
\begin{equation}
  \partial_t\bm M=-\gamma\mu_0\,\bm M\times\bm H+\frac\alpha{M_s}\,\bm M\times\partial_t\bm M ,
\end{equation}
with $\gamma>0$ the gyromagnetic ratio and $\alpha$ the damping. We write
\begin{gather}
  \omega_M=\gamma\mu_0M_s,\qquad \omega_H\coloneqq \gamma\mu_0H_0,\nonumber\\
  \tilde\omega_H\coloneqq \omega_H-i\alpha\omega .
\end{gather}
Linearised in the precessing parts $\bm m=(0,m_y,m_z)$ and $\bm h$ of the
magnetisation and the field,
\begin{align}
  i\omega m_y&=\tilde\omega_H m_z-\omega_Mh_z,\nonumber\\
  i\omega m_z&=\omega_Mh_y-\tilde\omega_Hm_y .
\end{align}
Without a drive, the in-plane component $h_y$ is the field $h$ of the mode. For
a film, $B_z=\mu_0(h_z+m_z)$ is continuous and vanishes outside, so
\begin{equation}
  h_z=-m_z .
\end{equation}
The first line then gives
\begin{equation}
  m_z=\frac{i\omega}{\tilde\omega_H+\omega_M}\,m_y .
\end{equation}
Inserting this into the second, $m_y=\chi h_y$ with
\begin{equation}\label{eq:chi}
  \chi=\frac{(\tilde\omega_H+\omega_M)\,\omega_M}{\tilde\omega_H(\tilde\omega_H+\omega_M)-\omega^2} .
\end{equation}
At zero field and without damping $\chi=-\omega_M^2/\omega^2$. At $q=0$,
dividing $\DD$ of Eq.~\eqref{eq:den} by $d+\Lambda_S$ turns the condition
$\DD=0$ into
\begin{equation}\label{eq:oneNchi}
  1+N\chi=0,\qquad N=\frac{d_F}{2(d+\Lambda_S)} ,
\end{equation}
with $N$ the field factor of Eq.~\eqref{eq:magnon}. With Eq.~\eqref{eq:chi} this
is the Kittel formula~\cite{Kittel1948},
\begin{equation}\label{eq:kittel}
  \omega^2=(\tilde\omega_H+\omega_M)(\tilde\omega_H+N\omega_M) .
\end{equation}

An easy-axis antiferromagnet with its N\'eel vector along $x$ responds to $h_y$
with~\cite{KefferKittel1952}
\begin{equation}
  \chi=\frac{\chi_\perp\,\omega_A^2}{\omega_A^2-\omega^2} ,
\end{equation}
with $\omega_A$ its resonance frequency and $\chi_\perp$ its static transverse
susceptibility. At $q=0$, Eq.~\eqref{eq:oneNchi} gives the uniform mode
\begin{equation}\label{eq:afm}
  \omega^2=\omega_A^2\,(1+N\chi_\perp) .
\end{equation}
At finite $q$, let $\omega_q$ be the photon frequency of Eq.~\eqref{eq:photon},
\begin{equation}
  \omega_q^2\coloneqq \bar c^2q^2\,\frac d{d+\Lambda_S} .
\end{equation}
The condition $\DD=0$ then gives the polariton
\begin{equation}
  (\omega^2-\omega_A^2)(\omega^2-\omega_q^2)=N\chi_\perp\,\omega_A^2\,\omega^2 .
\end{equation}
This is the classical form of the hybridisation of antiferromagnetic magnons
with the photon of the structure found in Ref.~\cite{Gordeeva2026}. 

\subsection{How the kernel moves the screening length}
Let the kernel change by $\delta k(z)$ and the profile from $e$ to $e+\delta e$.
The boundary conditions of Eq.~\eqref{eq:eeq} do not change, so
$\partial_z\delta e=0$ at both faces. To first order,
\begin{equation}
  \partial_z^2\delta e=\frac k{\lambda_0^2}\,\delta e+\frac{\delta k}{\lambda_0^2}\,e .
\end{equation}
Multiply this by $e$, multiply $\partial_z^2e=ke/\lambda_0^2$ by $\delta e$, and
subtract. The terms with $k$ cancel, and the left side is a total derivative,
\begin{equation}
  \partial_z\big[e\,\partial_z\delta e-\delta e\,\partial_ze\big]=\frac{\delta k}{\lambda_0^2}\,e^2 .
\end{equation}
Integrate from $0$ to $d_S$. At the outer face both slopes vanish. At the inner
face $\partial_z\delta e=0$ and $\partial_ze=-1$, so the bracket equals
$\delta e(0)=\delta\Lambda_S$. Hence
\begin{equation}\label{eq:dLam}
  \delta\Lambda_S=-\frac1{\lambda_0^2}\int_0^{d_S}e(z)^2\,\delta k(z)\,dz .
\end{equation}
A change of the kernel counts with the square of the screening profile, so it
matters most at the inner face. For a change that does not depend on depth,
inserting Eq.~\eqref{eq:eprofile} and integrating,
\begin{equation}\label{eq:dLamuniform}
  \frac{\partial\Lambda_S}{\partial k}=-\frac{\Lambda_S}{2k}\Big[1+\frac{2\kappa d_S}{\sinh2\kappa d_S}\Big] .
\end{equation}
The bracket is one for a thick electrode and two for a thin one.

\subsection{The resonance condition near the threshold}
The kernel is $k=k_\nh+k_H$, Eq.~\eqref{eq:kernel}, with $k_H$ the contribution
of the gap amplitude and $k_\nh$ the rest. Without the amplitude contribution
the denominator is $\DD_\nh$, which is Eq.~\eqref{eq:den} with $\Lambda_S$
evaluated for $k_\nh$. Its zero $\omega_0$ is the bare mode. For a uniform dc
current, to first order in $k_H$,
\begin{equation}
  \DD(\omega)\simeq\DD_\nh(\omega)+\frac{\partial\Lambda_S}{\partial k}\,k_H(\omega) .
\end{equation}
Near the bare mode
\begin{equation}
  \DD_\nh(\omega)\simeq\partial_\omega\DD_\nh\,(\omega-\omega_0) ,
\end{equation}
with the derivative taken at $\omega_0$. Near the threshold $k_H$ takes the
scaling form of Eq.~\eqref{eq:scaling},
\begin{gather}
  k_H\simeq\zeta^{2/3}F(Y),\nonumber\\
  \zeta=\frac\Gamma\Delta,\qquad Y=\frac{\omega-2E_g}s,\qquad s=\Delta\zeta^{2/3} .
\end{gather}
Here $\zeta$ is the pair-breaking rate in units of the gap, and $Y$ is the
frequency measured from the pair threshold $2E_g$ of Eq.~\eqref{eq:Eg} in units
of the depairing scale $s$. The function $F$ is computed in
Sec.~\ref{app:edgeF}. The condition $\DD=0$ then reads
\begin{equation}\label{eq:pre}
  \partial_\omega\DD_\nh\,(\omega-\omega_0)+\frac{\partial\Lambda_S}{\partial k}\,\zeta^{2/3}F(Y)=0 .
\end{equation}
Measure the bare mode from the threshold in the same units as $Y$,
\begin{equation}
  Y_0=\frac{\omega_0-2E_g}s,\qquad \omega-\omega_0=s\,(Y-Y_0) .
\end{equation}
Divide Eq.~\eqref{eq:pre} by
\begin{equation}
  s\,\partial_\omega\DD_\nh=\Delta\,\zeta^{2/3}\,\partial_\omega\DD_\nh .
\end{equation}
The factor $\zeta^{2/3}$ cancels, and
\begin{equation}
  Y-Y_0=\nu\,F(Y),\qquad \nu=-\frac{\partial\Lambda_S/\partial k}{\Delta\,\partial_\omega\DD_\nh} .
\end{equation}
This is Eq.~\eqref{eq:edge} with the first form of $\nu$ in Eq.~\eqref{eq:nu}.
For the second form, differentiate $\DD_\nh(\omega_0)=0$ with respect to a
uniform change of $k$,
\begin{equation}
  \partial_\omega\DD_\nh\,\frac{\partial\omega_0}{\partial k}+\frac{\partial\Lambda_S}{\partial k}=0 .
\end{equation}
Solving for $\partial\omega_0/\partial k$ and comparing with the first form,
\begin{equation}\label{eq:nusecond}
  \nu=\frac1\Delta\,\frac{\partial\omega_0}{\partial k} .
\end{equation}

\subsection{The sensitivity \texorpdfstring{$\nu$}{nu}}
The kernel enters $\DD_\nh$ only through the screening length. The second form
of $\nu$, Eq.~\eqref{eq:nusecond}, is therefore a chain rule,
\begin{equation}\label{eq:nuchain}
  \nu=\frac1\Delta\,\frac{\partial\omega_0}{\partial\Lambda_S}\,\frac{\partial\Lambda_S}{\partial k} .
\end{equation}
The second factor is negative by Eq.~\eqref{eq:dLamuniform}. The first is the
shift of the bare mode per unit change of $\Lambda_S$. We take it from the mode
frequencies with $\Lambda_S$ treated as a constant, which neglects the
dependence of $\Lambda_S$ on frequency.

For the photon of Eq.~\eqref{eq:photon} and the zero-field magnon of
Eq.~\eqref{eq:magnon},
\begin{equation}
  \omega_0^2\propto\frac1{d+\Lambda_S} ,
\end{equation}
with a factor that does not contain $\Lambda_S$. Differentiating,
\begin{equation}
  \frac{\partial\omega_0}{\partial\Lambda_S}=-\frac{\omega_0}{2(d+\Lambda_S)} .
\end{equation}
Inserting this into Eq.~\eqref{eq:nuchain} gives Eq.~\eqref{eq:nusize},
\begin{equation}\label{eq:nu0}
  \nu=\frac{\omega_0}{2\Delta}\,\frac{|\partial\Lambda_S/\partial k|}{d+\Lambda_S} .
\end{equation}

For a magnet at $q=0$, $\Lambda_S$ enters $\omega_0$ only through the field
factor $N$ of Eq.~\eqref{eq:oneNchi}, and
\begin{equation}
  \frac{\partial N}{\partial\Lambda_S}=-\frac N{d+\Lambda_S},\qquad
  \frac{\partial\omega_0}{\partial\Lambda_S}=-\frac N{d+\Lambda_S}\,\frac{\partial\omega_0}{\partial N} .
\end{equation}
Equation~\eqref{eq:nuchain} becomes
\begin{equation}
  \nu=\frac{\omega_0}{2\Delta}\,\frac{|\partial\Lambda_S/\partial k|}{d+\Lambda_S}\,r,\qquad
  r\coloneqq \frac{2N}{\omega_0}\,\frac{\partial\omega_0}{\partial N} .
\end{equation}
This is Eq.~\eqref{eq:nu0} times a factor $r$, which measures how strongly the
mode depends on the field factor. The two magnets differ only in $r$.

For the ferromagnet without damping, the Kittel formula, Eq.~\eqref{eq:kittel},
is
\begin{equation}
  \omega_0^2=(\omega_H+\omega_M)(\omega_H+N\omega_M) .
\end{equation}
Differentiating with respect to $N$ and using the formula once more,
\begin{equation}
  \frac{\partial\omega_0}{\partial N}=\frac{(\omega_H+\omega_M)\,\omega_M}{2\omega_0},\qquad
  r=\frac{N\omega_M}{\omega_H+N\omega_M} .
\end{equation}
At zero field $r=1$, and Eq.~\eqref{eq:nu0} is recovered. At a given $\omega_0$
an applied field reduces $\nu$ by the factor $r$.

For the uniform antiferromagnetic mode, Eq.~\eqref{eq:afm} with
$\omega=\omega_0$ gives
\begin{equation}
  \frac{\partial\omega_0}{\partial N}=\frac{\chi_\perp\,\omega_A^2}{2\omega_0},\qquad
  r=\frac{N\chi_\perp}{1+N\chi_\perp} .
\end{equation}
The magnet fills at most the enclosed layer, $d_F\le2d$, so $N<1$ and the factor
$r$ is smaller than $\chi_\perp$. 

\subsection{Magnetic response}
Let a driving field $h_{\rm rf}$ act on the magnet in addition to $h$. Then
$m=\chi(h+h_{\rm rf})$, and Eq.~\eqref{eq:across} with Eq.~\eqref{eq:outer}
gives
\begin{equation}\label{eq:driven}
  \DD h=-\frac{d_F}2\,\chi\,h_{\rm rf} .
\end{equation}
Every response of the structure has the zeros of $\DD$ as its poles.

At $q=0$ the field between the electrodes follows the magnetisation. Moving the
magnetic term of $\DD$ in Eq.~\eqref{eq:driven} to the right side and dividing
by $d+\Lambda_S$ gives
\begin{equation}
  h=-N\chi\,(h+h_{\rm rf})=-Nm ,
\end{equation}
with $N$ the field factor of Eq.~\eqref{eq:oneNchi}. Inserting this into
$m=\chi(h+h_{\rm rf})$ and using Eq.~\eqref{eq:chi},
\begin{align}
  \frac m{h_{\rm rf}}&=\frac\chi{1+N\chi}\nonumber\\
  &=-\frac{(\tilde\omega_H+\omega_M)\,\omega_M}{\omega^2-(\tilde\omega_H+\omega_M)(\tilde\omega_H+N\omega_M)} . \label{eq:mh}
\end{align}
Figures~\ref{fig:sweep}(a,b) and \ref{fig:pin}(a,b) show its imaginary part.

At finite $q$, Eq.~\eqref{eq:driven} gives
\begin{equation}
  h=-\frac{d_F}2\,\frac\chi\DD\,h_{\rm rf} .
\end{equation}
Inserting this into $m=\chi(h+h_{\rm rf})$ and using Eq.~\eqref{eq:den},
\begin{equation}\label{eq:mq}
  \frac m{h_{\rm rf}}=\frac{\chi}{\DD}\Big[\Lambda_S+d\,\Big(1-\frac{\bar c^2q^2}{\omega^2}\Big)\Big] .
\end{equation}
Figure~\ref{fig:modes}(b,c) shows its imaginary part. For the empty structure there
is no magnetisation to drive. An electromagnetic source of another kind takes the place of
the magnetic drive on the right side of Eq.~\eqref{eq:driven}. An example is
the source on the gap in Eq.~\eqref{eq:drivenf}. The field $h$ then responds
as $1/\DD$, so long as the source does not alter the boundary conditions of the Maxwell equations. We quantify this response using a spectral response $G_\text{ph}$ which has the same resonance as $1/\mathcal{D}$. Let $\omega_{\rm ph}$ be the photon frequency at
the smallest current of the sweep and $\Lambda_{\rm ph}$ the real part of
$\Lambda_S$ at $\omega_{\rm ph}$ and that current. Figure~\ref{fig:modes}(a)
shows the imaginary part of
\begin{equation}\label{eq:Gph}
  G_{\rm ph}\coloneqq -\frac{d+\Lambda_{\rm ph}}{\omega^2\,\DD} .
\end{equation}
The prefactor is a normalisation, which the next steps explain. The wave
vector is held fixed during a sweep. By Eq.~\eqref{eq:photon} it is
given by
\begin{equation}\label{eq:qfix}
  \bar c^2q^2\,d=\omega_{\rm ph}^2\,(d+\Lambda_{\rm ph}) .
\end{equation}
For a lossless electrode with a constant kernel, $\Lambda_S=\Lambda_{\rm ph}$ at
all frequencies. Equation~\eqref{eq:den} with $\chi=0$ and Eq.~\eqref{eq:qfix}
then give
\begin{equation}
  \DD=(d+\Lambda_{\rm ph})\Big(1-\frac{\omega_{\rm ph}^2}{\omega^2}\Big),\qquad
  G_{\rm ph}=\frac1{\omega_{\rm ph}^2-\omega^2} .
\end{equation}
In this limit $G_{\rm ph}$ is therefore the response of an oscillator at
$\omega_{\rm ph}$. 
With the full kernel, the power that such a source delivers is
${\rm Im}\,G_{\rm ph}$ times a real factor that varies smoothly with $\omega$.
Therefore ${\rm Im}\,G_{\rm ph}$ gives the absorption line of the photon.

%----------------------------------------------------------------------
\section{LINEARIZED USADEL EQUATION AND THE KERNEL}\label{app:kernel}
This section derives Eqs.~\eqref{eq:Eg} and \eqref{eq:kernel}. The response of
a dirty superconductor with a dc current was obtained in
Refs.~\cite{Ovchinnikov1970,OI1978} and rederived in Ref.~\cite{Polkin2026}.
The derivation takes a state that is uniform in space and an ac field
without a wave vector. Section~\ref{app:finiteq} adds the wave vector of the
photon and the variation across the depth of the electrode.

\subsection{Usadel equation with a condensate momentum}
In the dirty limit the electrons are described by the quasiclassical Green
function $g$~\cite{Usadel1970,Belzig1999}. It is a $2\times2$ matrix in
electron--hole space, written with the Pauli matrices $\tau_i$, and it obeys
$g^2=1$. In equilibrium it depends on the Matsubara frequency
$\omega_n\coloneqq \pi T(2n+1)$, with $T$ the temperature and $n$ an integer, in
units with $\hbar=k_B=1$. We remove the phase $\varphi$ of the order
parameter by a gauge transformation, so that $\Delta$ is real and the pairing
term is $\Delta\tau_1$. The phase gradient then combines with the vector
potential $A_x$ into the gauge-invariant condensate momentum
\begin{equation}
  Q\coloneqq \partial_x\varphi-\frac{2\pi}{\Phi_0}A_x ,
\end{equation}
with $\Phi_0$ the superconducting flux quantum. Here $\varphi$ and $A_x$ are
taken before the transformation. After it $\varphi=0$, and the transformed
vector potential gives the same $Q$. The momentum enters through the
gauge-covariant gradient that acts on $g$. In a state that does not vary along
$x$, $\partial_xg=0$, and the gradient reduces to
\begin{equation}\label{eq:covariant_derivative_uniform}
  \hat\partial_xg=\frac i2[Q\tau_3,g] .
\end{equation}
The Usadel equation is then
\begin{equation}\label{eq:usadelgrad}
  D\,\hat\partial(g\,\hat\partial g)-[\omega_n\tau_3+\Delta\tau_1,g]=0 ,
\end{equation}
with $D$ the diffusion constant. When the momentum depends on time, as will be
the case in our linear response treatment later, $g$ depends on two times. We
work throughout in Matsubara frequency, where $g$ then depends on two
frequencies, $g(\omega_k,\omega_m)$, one for each time~\cite{Kopnin2001}. The quantity $g$ is
related to an imaginary-time description of the Green function via
$g(\tau,\tau') = T^2 \sum_{km} e^{-i\omega_k \tau} e^{i\omega_m\tau'}
g(\omega_k,\omega_m)$. A product of two such two-frequency dependent functions
$A$ and $B$ is a sum over the intermediate frequency,
\begin{equation}\label{eq:product}
  (AB)(\omega_k,\omega_m)=T\sum_lA(\omega_k,\omega_l)B(\omega_l,\omega_m) .
\end{equation}
 A static function depends only on the
difference of the two times, so it is diagonal,
\begin{equation}\label{eq:diag}
  g(\omega_k,\omega_m)=\frac{\delta_{\omega_k\omega_m}}Tg(\omega_k) ,
\end{equation}
with $g(\omega_k)$ the function of one frequency in the equation above. In the
commutator, $\omega_n\tau_3$ stands for $\omega_k\tau_3$ on the left of
$g(\omega_k,\omega_m)$ and for $\omega_m\tau_3$ on its right, since it is the
time derivative at the left or the right time. The momentum enters the products
like any other function, and a static momentum is diagonal. With $g^2=1$,
\begin{align}
  [Q\tau_3,g\,[Q\tau_3,g]]&=Q\tau_3gQ\tau_3g-gQ\tau_3gQ\tau_3\nonumber\\
  &=[Q\tau_3gQ\tau_3,g] ,
\end{align}
so the gradient term is
\begin{equation}
  D\,\hat\partial(g\,\hat\partial g)=-\frac D4\,[Q\tau_3gQ\tau_3,g] ,
\end{equation}
and the Usadel equation becomes a single commutator,
\begin{equation}\label{eq:usadel}
  [\Xi,g]=0,\qquad \Xi\coloneqq \omega_n\tau_3+\Delta\tau_1+\frac D4\,Q\tau_3gQ\tau_3 .
\end{equation}
For the static momentum $Q_0$ the last term of $\Xi$ is
\begin{equation}
  \frac D4\,Q_0^2\,\tau_3g\tau_3=\frac\Gamma2\,\tau_3g\tau_3,\qquad \Gamma=\frac{DQ_0^2}2 .
\end{equation}

\subsection{Static solution and spectral gap}
We write the static solution with an angle $\theta(\omega_n)$,
\begin{equation}
  g=\cos\theta\,\tau_3+\sin\theta\,\tau_1 ,
\end{equation}
which obeys $g^2=1$ for any $\theta$. Then
\begin{equation}
  \tau_3g\tau_3=\cos\theta\,\tau_3-\sin\theta\,\tau_1 ,
\end{equation}
and $\Xi$ of Eq.~\eqref{eq:usadel} is
\begin{equation}
  \Xi=\Big(\omega_n+\frac\Gamma2\cos\theta\Big)\tau_3+\Big(\Delta-\frac\Gamma2\sin\theta\Big)\tau_1 .
\end{equation}
Two combinations of $\tau_3$ and $\tau_1$ commute only if they are proportional,
so
\begin{equation}\label{eq:Xibg}
  \Xi=b\,g
\end{equation}
with a scalar $b$. Equating the ratios of the two components,
\begin{gather}
  \omega_n\sin\theta+\Gamma\sin\theta\cos\theta-\Delta\cos\theta=0,\nonumber\\
  b=\frac{\omega_n}{\cos\theta}+\frac\Gamma2 . \label{eq:static}
\end{gather}
Divide the first by $\Delta\sin\theta$ and write
\begin{equation}
  \Theta\coloneqq \cot\theta,\qquad \zeta=\frac\Gamma\Delta .
\end{equation}
Then
\begin{equation}
  \frac{\omega_n}\Delta=\Theta-\frac{\zeta\,\Theta}{\sqrt{1+\Theta^2}} .
\end{equation}
On the real energy axis, with energy $\mathcal E$, set $\omega_n\to-i\mathcal E$
and $\Theta\to-i\tilde\Theta$,
\begin{equation}\label{eq:AGreal}
  \frac{\mathcal E}\Delta=\tilde\Theta\Big[1-\frac\zeta{\sqrt{1-\tilde\Theta^2}}\Big] .
\end{equation}
For real $0<\tilde\Theta<1$, $\cos\theta$ is imaginary, and the density of
states, which is ${\rm Re}\cos\theta$ on the real axis, vanishes. The largest
energy on this branch is the spectral gap. Setting the derivative of
Eq.~\eqref{eq:AGreal} with respect to $\tilde\Theta$ to zero gives
\begin{equation}
  \sqrt{1-\tilde\Theta^2}=\zeta^{1/3} ,
\end{equation}
and inserting this,
\begin{equation}
  E_g=\Delta(1-\zeta^{2/3})^{3/2} ,
\end{equation}
which is Eq.~\eqref{eq:Eg}~\cite{AG1961}. The gap itself follows from the gap
equation, which at zero temperature gives~\cite{AG1961}
\begin{equation}
  \ln\frac{\Delta_{00}}\Delta=\frac{\pi\zeta}4 ,
\end{equation}
with $\Delta_{00}$ the gap at zero current and zero temperature.

\subsection{Linear response}
Add a small change $\delta\Delta$ of the gap and a small ac momentum,
\begin{equation}
  Q=Q_0\,(1+\qac) ,
\end{equation}
both at a bosonic Matsubara frequency $\Omega$, an even multiple of $\pi T$,
meaning $q_\text{ac} \propto e^{-i\Omega \tau}$. Here $\qac$ is the ac momentum
in units of $Q_0$. In the gauge with real $\Delta$ it is set by the ac
part $\delta A_x$ of the vector potential, $Q_0\qac=-(2\pi/\Phi_0)\delta A_x$,
and so by the electric field $E=i\omega\delta A_x$. In this section $\qac$ is a
given drive. Section~\ref{app:em} fixes it through Maxwell's equations, with
the conductivity of Eq.~\eqref{eq:kdef}. The retarded physical response at a
particular frequency $\omega$ is obtained from the final expressions by analytic
continuation $i\Omega \to \omega + i0^+$. The perturbation is local in time and
varies as $e^{-i\omega t}$ in real time. Since $q_\text{ac}(\tau,\tau') =
q_\text{ac}(\tau)\delta(\tau-\tau')$ when acting on a two-time Green function,
in frequency space it therefore connects $\omega_m+\Omega$ on the left to
$\omega_m$ on the right,
\begin{equation}\label{eq:qform}
  \qac(\omega_k,\omega_m)=\frac{\delta_{\omega_k,\omega_m+\Omega}}T\qac ,
\end{equation}
and $\delta\Delta$ has the same form. Write $g$ as the static solution plus a
part $\delta g$ linear in $\delta\Delta$ and $\qac$. The $\tau_1$ component of
$\delta g$ is the change of the pair amplitude, which enters the gap equation,
and together with the $\tau_3$ component it gives the ac current. Like the
perturbation, $\delta g$ has the form
\begin{equation}\label{eq:dgform}
  \delta g(\omega_k,\omega_m)=\frac{\delta_{\omega_k,\omega_m+\Omega}}T\delta g ,
\end{equation}
with an amplitude $\delta g$ that depends on $\omega_m$. It therefore connects
the two frequencies
\begin{equation}
  \omega_1\coloneqq \omega_n+\Omega,\qquad \omega_2\coloneqq \omega_n ,
\end{equation}
and we write $g_i$, $\theta_i$ and $b_i$ for the static quantities at
$\omega_i$.

By Eqs.~\eqref{eq:product} and \eqref{eq:diag}, a static factor to the left of the perturbation sits at $\omega_1$ and one
to its right at $\omega_2$~\cite{Kopnin2001}, \textit{e.g.}
\begin{equation}
  T\sum_lg(\omega_1,\omega_l)\delta g(\omega_l,\omega_2)=\frac1Tg_1\delta g .
\end{equation}
The same holds with $\qac$ or $\delta\Delta$ in
place of $\delta g$, and for $\omega_n\tau_3$.  In the pair-breaking term of Eq.~\eqref{eq:usadel} write
$Q=Q_0(1+\qac)$, with $\qac$ the function of Eq.~\eqref{eq:qform}, and use
$DQ_0^2/4=\Gamma/2$. Its part of first order is
\begin{equation}
  \frac\Gamma2\big(\qac\tau_3g\tau_3+\tau_3g\tau_3\qac+\tau_3\delta g\tau_3\big) .
\end{equation}
In the first term the static $g$ stands to the right of the perturbation, and in the
second to its left. 
With this rule the change of $\Xi$ is
\begin{equation}\label{eq:dXi}
  \delta\Xi=\delta\Delta\,\tau_1+\frac\Gamma2\,\qac\,\tau_3(g_1+g_2)\tau_3+\frac\Gamma2\,\tau_3\delta g\,\tau_3 .
\end{equation}
The first term is the change of the gap. The second is the oscillating pair
breaking. The third feeds the response back into the pair breaking. The
sums of the two sines and of the two cosines appear throughout our calculations,
\begin{equation}
  \mathcal S\coloneqq \sin\theta_1+\sin\theta_2,\qquad \mathcal C\coloneqq \cos\theta_1+\cos\theta_2 .
\end{equation}

Linearising $[\Xi,g]=0$ with $\Xi_i=b_ig_i$, Eq.~\eqref{eq:Xibg},
\begin{equation}
  b_1g_1\delta g-b_2\,\delta g\,g_2=g_1\delta\Xi-\delta\Xi\,g_2 .
\end{equation}
Linearising $g^2=1$ gives
\begin{equation}
  g_1\delta g+\delta g\,g_2=0 .
\end{equation}
Use it on the left side and multiply from the left by $g_1$,
\begin{equation}\label{eq:linear}
  \delta g=\frac{\delta\Xi-g_1\delta\Xi\,g_2}{b_1+b_2} .
\end{equation}

Both sides contain only $\tau_3$ and $\tau_1$. Components of $\delta g$
along $\tau_0$ and $\tau_2$ have no source and vanish
(Sec.~\ref{app:finiteq}). We write
\begin{gather}
  \delta g=p\,\tau_3+c\,\tau_1,\qquad \delta\Xi=Z_3\tau_3+Z_1\tau_1,\nonumber\\
  P\coloneqq \cos(\theta_1+\theta_2),\qquad U\coloneqq \sin(\theta_1+\theta_2),\nonumber\\
  \beta\coloneqq b_1+b_2 .
\end{gather}
Multiplying out the Pauli matrices,
\begin{align}
  g_1\tau_3g_2&=P\tau_3+U\tau_1,\nonumber\\
  g_1\tau_1g_2&=U\tau_3-P\tau_1 .
\end{align}
Equation~\eqref{eq:linear} is therefore
\begin{align}
  \beta\,p&=(1-P)Z_3-UZ_1,\nonumber\\
  \beta\,c&=(1+P)Z_1-UZ_3 . \label{eq:map}
\end{align}
The components of Eq.~\eqref{eq:dXi} are
\begin{align}
  Z_3&=\frac\Gamma2\,\qac\,\mathcal C+\frac\Gamma2\,p,\nonumber\\
  Z_1&=\delta\Delta-\frac\Gamma2\,\qac\,\mathcal S-\frac\Gamma2\,c .
\end{align}
Insert them into Eqs.~\eqref{eq:map} and move the terms with $p$ and $c$ to the
left. First take $\qac=0$. Then
\begin{equation}\label{eq:system}
  \begin{pmatrix}\beta-\frac\Gamma2(1-P)&-\frac\Gamma2U\\[2pt] \frac\Gamma2U&\beta+\frac\Gamma2(1+P)\end{pmatrix}
  \begin{pmatrix}p\\ c\end{pmatrix}=\delta\Delta\begin{pmatrix}-U\\ 1+P\end{pmatrix} .
\end{equation}
Since $P^2+U^2=1$, the determinant of the matrix is $\beta(\beta+\Gamma P)$.
Solving, with $p=p_\Delta\delta\Delta$ and $c=c_\Delta\delta\Delta$,
\begin{equation}\label{eq:aDcD}
  p_\Delta=-\frac U{\beta+\Gamma P},\qquad c_\Delta=\frac{1+P}{\beta+\Gamma P} .
\end{equation}

The ac momentum enters Eqs.~\eqref{eq:map} through the source
\begin{equation}
  \frac\Gamma2\,\qac\begin{pmatrix}(1-P)\mathcal C+U\mathcal S\\ -(1+P)\mathcal S-U\mathcal C\end{pmatrix} .
\end{equation}
The identity
\begin{equation}\label{eq:identity}
  U\,\mathcal C=(1+P)\mathcal S ,
\end{equation}
which follows from the sum-to-product formulas, and $U^2=(1-P)(1+P)$ reduce this
source to
\begin{equation}
  -\Gamma\,\mathcal S\,\qac\begin{pmatrix}-U\\ 1+P\end{pmatrix} .
\end{equation}
It is proportional to the source of Eq.~\eqref{eq:system}. An ac momentum thus
produces a change $\delta g$ in the Green function $g \to g + \delta g$ which
looks exactly like a change of the order parameter
$\Delta \to \Delta + \delta \Delta$ by $-\Gamma\mathcal S\qac$ with no ac
momentum. The full response determining $\delta g$, through the quantities $p$
and $c$, is therefore
\begin{equation}\label{eq:resp}
  \begin{pmatrix}p\\ c\end{pmatrix}=\begin{pmatrix}p_\Delta\\ c_\Delta\end{pmatrix}\big[\delta\Delta-\Gamma\mathcal S\,\qac\big] .
\end{equation}

\subsection{Gap equation}
The gap obeys the self-consistency equation
\begin{equation}\label{eq:selfcons}
  \Delta=\lambda_{\rm BCS}\,\pi T\sum_n\sin\theta ,
\end{equation}
with $\lambda_{\rm BCS}$ the pairing constant and a cutoff on the sum.
\begin{equation}\label{eq:dgap}
  \delta\Delta=\lambda_{\rm BCS}\,\pi T\sum_nc .
\end{equation}
Equation~\eqref{eq:selfcons} divided by $\lambda_{\rm BCS}\Delta$ is
\begin{equation}
  \frac1{\lambda_{\rm BCS}}=\pi T\sum_n\frac{\sin\theta}\Delta .
\end{equation}
A shift of the summation index by $\Omega/2\pi T$ does not change this sum once
the cutoff is removed, so it can be written with both frequencies,
\begin{equation}\label{eq:lambdasym}
  \frac1{\lambda_{\rm BCS}}=\pi T\sum_n\frac{\mathcal S}{2\Delta} .
\end{equation}
Divide Eq.~\eqref{eq:dgap} by $\lambda_{\rm BCS}$ and insert $c$ from
Eq.~\eqref{eq:resp},
\begin{equation}
  \frac{\delta\Delta}{\lambda_{\rm BCS}}=\pi T\sum_nc_\Delta\big[\delta\Delta-\Gamma\mathcal S\,\qac\big] .
\end{equation}
Insert Eq.~\eqref{eq:lambdasym} on the left and collect the terms with
$\delta\Delta$. This gives
\begin{gather}
  \HH\,\delta\Delta=-\Gamma\,\VV\,\qac ,\label{eq:gapeq}\\
  \HH\coloneqq \pi T\sum_n\Big[\frac{\mathcal S}{2\Delta}-c_\Delta\Big],\label{eq:Hsum}\\
  \VV\coloneqq \pi T\sum_n\mathcal S\,c_\Delta . \label{eq:HV}
\end{gather}
The two terms of $\HH$ each grow as the logarithm of the cutoff. Their
difference converges, and no cutoff remains. In the absence of an external drive, a nonzero solution
for $\delta\Delta$ requires a zero of the analytically continued inverse
amplitude susceptibility $\mathcal H_\Delta(z)$. This condition determines the
intrinsic amplitude dynamics, but does not imply that the system oscillates
spontaneously. A finite amplitude fluctuation must first be produced by an
external drive or an initial perturbation. The singularities of
$1/\mathcal H_\Delta(z)$ then determine both the driven response and the free
evolution after the drive has been removed. At zero current, the characteristic
Higgs energy $2\Delta$ coincides with the two-quasiparticle continuum. In the
time domain, it produces oscillations near $2\Delta$ with algebraic decay. In
the present setup, the dc momentum enables the ac momentum to drive this
amplitude response linearly through the source term
$-\Gamma\mathcal V q_{\mathrm{ac}}$. So $1/\HH$ is the response of the
amplitude.

\subsection{Current and kernel}
In the dirty limit the supercurrent is~\cite{Usadel1970,Belzig1999}
\begin{align}
  j&\propto\pi T\sum_n\tfrac12{\rm tr}\big[\tau_3g\,\hat\partial g\big]\nonumber\\
  &\propto\pi T\sum_n\Big(Q-\tfrac12{\rm tr}\big[\tau_3gQ\tau_3g\big]\Big) ,
\end{align}
where the second form uses $g^2=1$. For the static state the parenthesis is
\begin{equation}
  Q_0\,(1-\cos2\theta)=2Q_0\sin^2\theta .
\end{equation}
To first order the momentum between the two factors of $g$ and each factor of
$g$ change. With $\frac12{\rm tr}[\tau_3g_1\tau_3g_2]=P$, the change of the
parenthesis is $-\frac{Q_0}2\mathcal J$ with
\begin{equation}
  \mathcal J\coloneqq 2\big[p\mathcal C-c\mathcal S\big]+2\qac(P-1) .
\end{equation}
Insert Eq.~\eqref{eq:resp} and use the identity of Eq.~\eqref{eq:identity},
\begin{equation}
  p_\Delta\mathcal C-c_\Delta\mathcal S=-2\mathcal S\,c_\Delta .
\end{equation}
Then
\begin{equation}\label{eq:calJ}
  \mathcal J=\big[2(P-1)+4\Gamma\mathcal S^2c_\Delta\big]\qac-4\mathcal S\,c_\Delta\,\delta\Delta .
\end{equation}
The first term is the ac current with the gap held fixed. The second is the
current that a change of the gap produces. Summed over $n$, its coefficient is
$-4\VV$. We underline that both terms in Eq. (\ref{eq:calJ}) are ultimately
driven by $q_\text{ac}$. The drive of the gap by the ac momentum and the ac
current produced by the gap are governed by the same coupling.

The kernel $k$ of Eq.~\eqref{eq:kdef} is normalised so that $k=1$ is the London
response with penetration depth $\lambda_0$. It is therefore the ac current
divided by the London current at the same ac momentum. The London case is zero
dc current, zero frequency and zero temperature, where $\pi T\sum_n$ becomes
$\frac12\int d\omega_n$. Then $p=c=0$, the two angles are equal, and
\begin{equation}
  P-1=-2\sin^2\theta,\qquad \sin\theta=\frac{\Delta_{00}}{\sqrt{\omega_n^2+\Delta_{00}^2}} ,
\end{equation}
so
\begin{gather}
  \pi T\sum_n\mathcal J=K_{00}\,\qac,\nonumber\\
  K_{00}\coloneqq -2\int_{-\infty}^\infty\frac{\Delta_{00}^2\,d\omega_n}{\omega_n^2+\Delta_{00}^2}=-2\pi\Delta_{00} .
\end{gather}
Hence
\begin{equation}
  k=\frac{\pi T\sum_n\mathcal J}{K_{00}\,\qac} .
\end{equation}
With $\delta\Delta$ from Eq.~\eqref{eq:gapeq} this is Eq.~\eqref{eq:kernel},
\begin{gather}
  k=k_\nh+k_H,\qquad k_H=\frac{-4\VV}{K_{00}}\,\frac{\delta\Delta}{\qac}=-\frac{2\Gamma}{\pi\Delta_{00}}\,\frac{\VV^2}{\HH},\nonumber\\
  k_\nh=\frac1{K_{00}}\,\pi T\sum_n\big[2(P-1)+4\Gamma\mathcal S^2c_\Delta\big] .
\end{gather}
Each of the sums $k_\nh$, $\VV$ and $\HH$ is continued to real frequency by
$i\Omega\to\omega+i0^+$ before they are combined. Section~\ref{app:edgeF}
describes how they are evaluated.

%----------------------------------------------------------------------
\section{EVALUATING THE KERNEL}\label{app:edgeF}
Section~\ref{app:kernel} gives the kernel as sums over Matsubara frequencies.
The kernel is $k=k_\nh+k_H$, Eq.~\eqref{eq:kernel}, with $k_H$ the contribution
of the gap amplitude. The pair-breaking rate is $\Gamma$, and
$\zeta=\Gamma/\Delta$. Near the pair threshold $2E_g$, with $E_g$ the spectral
gap of Eq.~\eqref{eq:Eg}, $k_H$ takes the scaling form
$k_H\simeq\zeta^{2/3}F(Y)$, with $Y=(\omega-2E_g)/s$ and the depairing scale
$s=\Delta\zeta^{2/3}$. This section describes how the sums are evaluated at
real frequency, how this provides the amplitude response without dc current,
$\Gamma=0$, and shows why the sums take the scaling form of
Eq.~\eqref{eq:scaling} near the threshold. The expansion of the response near
the lowered threshold goes back to Ref.~\cite{OI1978}. Explicit integral forms
of the function $F$ for $\zeta\to0$, with no fitted constant, and its analytic
structure are given in Ref.~\cite{RDcompanion} and are not needed here.

\subsection{Real frequencies}
A summand of $k_\nh$, $\VV$ or $\HH$ depends on the two Matsubara frequencies
$\omega_1=\omega_n+\Omega$ and $\omega_2=\omega_n$ through the static angles
$\theta_i$ and the coefficients $b_i$ of Eq.~\eqref{eq:static}. On the real
axis, at energy $\mathcal E$, the retarded functions follow from
Eq.~\eqref{eq:static} with $\omega_n\to-i\mathcal E+0^+$, and the advanced ones
are
\begin{gather}
  \sin\theta^A=(\sin\theta^R)^*,\qquad \cos\theta^A=-(\cos\theta^R)^*,\nonumber\\
  b^A=(b^R)^* . \label{eq:adv}
\end{gather}
Let $\mathcal B$ be a summand, $\omega$ the real frequency that replaces
$i\Omega$, and $\mathcal E_{1,2}\coloneqq \mathcal
E\pm\omega/2$. We write $\mathcal B^{RA}$ for $\mathcal B$ with the retarded
functions at $\mathcal E_1$ and the advanced ones at $\mathcal E_2$, and
likewise $\mathcal B^{RR}$ and $\mathcal B^{AA}$.

Continue the summand from $i\omega_n$ to a complex energy $\mathcal E$, so
that the functions at $\omega_2$ have the energy $\mathcal E$ and those at
$\omega_1$ the energy $\mathcal E+i\Omega$, with $\Omega>0$. The summand is
analytic except on the two lines where one of these energies is real, the real
axis and the line ${\rm Im}\,\mathcal E=-\Omega$. Across each line the functions
concerned change from retarded to advanced. The Matsubara sum is an integral of
$\tanh(\mathcal E/2T)\mathcal B$ around the poles of the hyperbolic tangent,
which lie at $\mathcal E=i\omega_n$~\cite{Kopnin2001}. Opening this contour until it runs along
both sides of the two lines leaves on each line the difference of $\mathcal B$
just above and just below it. On the lower line we shift $\mathcal E$ by
$i\Omega$, which leaves the hyperbolic tangent unchanged because $\Omega$ is a
bosonic frequency.
Continuing $i\Omega\to\omega+i0^+$ and shifting $\mathcal E$
by $\mp\omega/2$ in the two terms then gives
\begin{multline}\label{eq:cont}
  \pi T\sum_n\mathcal B\to-\frac i4 \int^\infty_{-\infty} d\mathcal E\,\Big\{\tanh\frac{\mathcal E_2}{2T}\,\big(\mathcal B^{RR}-\mathcal B^{RA}\big)\\
  +\tanh\frac{\mathcal E_1}{2T}\,\big(\mathcal B^{RA}-\mathcal B^{AA}\big)\Big\} .
\end{multline}
At zero temperature each hyperbolic tangent is the sign of its argument.

For the figures we evaluate $k_\nh$, $\VV$ and $\HH$ from Eq.~\eqref{eq:cont} at
finite $\Gamma$. The static equation, Eq.~\eqref{eq:static}, is solved on the
real axis at each energy with a small broadening, and the integral is taken on a
uniform grid of energies. The kernels are calculated on a grid in $\Gamma^{2/3}$
and $\omega$ and interpolated linearly. Without current they reproduce the
Mattis--Bardeen absorption~\cite{MattisBardeen1958}, and near the threshold they
reproduce the absorption maximum of Ref.~\cite{OI1978}. The function $F$ of
Fig.~\ref{fig:edge}(b) is obtained by rescaling the Higgs contribution to the kernel as $k_H/\zeta^{2/3}$.

\subsection{The amplitude response without dc current}
At $\Gamma=0$ and zero temperature, where $\Delta=\Delta_{00}$, the static
solution of Eq.~\eqref{eq:static} is
\begin{gather}
  \sin\theta=\frac\Delta W,\qquad \cos\theta=\frac{\omega_n}W,\qquad b=W,\nonumber\\
  W\coloneqq \sqrt{\omega_n^2+\Delta^2} .
\end{gather}
Write $W_i$ for $W$ at $\omega_i$. The quantities of Sec.~\ref{app:kernel} are
then
\begin{gather}
  \mathcal S=\frac{\Delta\,(W_1+W_2)}{W_1W_2},\qquad \beta=W_1+W_2,\nonumber\\
  1+P=\frac{W_1W_2+\omega_1\omega_2-\Delta^2}{W_1W_2} ,
\end{gather}
and $c_\Delta=(1+P)/\beta$ by Eq.~\eqref{eq:aDcD}. The summand of $\HH$ in
Eq.~\eqref{eq:Hsum} combines to
\begin{align}
  \frac{\mathcal S}{2\Delta}-c_\Delta&=\frac{(W_1+W_2)^2-2(W_1W_2+\omega_1\omega_2-\Delta^2)}{2W_1W_2(W_1+W_2)}\nonumber\\
  &=\frac{\Omega^2+4\Delta^2}{2W_1W_2(W_1+W_2)} .
\end{align}
The second line uses $W_i^2=\omega_i^2+\Delta^2$ and $\omega_1-\omega_2=\Omega$.
With $\pi T\sum_n\to\frac12\int d\omega_n$ the integral is elementary,
\begin{align}
  \HH&=\frac{\Omega^2+4\Delta^2}4\int_{-\infty}^\infty\frac{d\omega_n}{W_1W_2(W_1+W_2)}\nonumber\\
  &=\frac{\sqrt{\Omega^2+4\Delta^2}}\Omega\,{\rm arsinh}\frac\Omega{2\Delta} .
\end{align}
Continuing $i\Omega\to\omega+i0^+$,
\begin{equation}
  \HH=\frac{\sqrt{4\Delta^2-\omega^2}}\omega\,\arcsin\frac\omega{2\Delta}\simeq\frac\pi2\sqrt{\frac{2\Delta-\omega}\Delta} ,
\end{equation}
where the last form holds near $\omega=2\Delta$. This zero is the amplitude
mode~\cite{Moor2017}.

\subsection{Scaling near the threshold}
We write
\begin{equation}
  a\coloneqq \zeta^{1/3},\qquad s=\Delta a^2,\qquad \Gamma=\Delta a^3 .
\end{equation}
On the real axis the static solution obeys Eq.~\eqref{eq:AGreal}, with
$\tilde\Theta=i\cot\theta$ and $\sin\theta=(1-\tilde\Theta^2)^{-1/2}$. Near the
gap we describe the retarded solution by a number $v$,
\begin{equation}\label{eq:vdef}
  \sin\theta^R=\frac1{a v},\qquad \tilde\Theta=\sqrt{1-a^2v^2} .
\end{equation}
Equation~\eqref{eq:AGreal} then reads
\begin{equation}
  \frac{\mathcal E}\Delta=\sqrt{1-a^2v^2}\,\Big(1-\frac{a^2}v\Big)\simeq1-a^2\Big(\frac{v^2}2+\frac1v\Big) .
\end{equation}
Measure the energy from the gap in units of the depairing scale,
\begin{equation}
  X\coloneqq \frac{\mathcal E-\Delta}s .
\end{equation}
To leading order in $a$,
\begin{equation}\label{eq:cubic}
  v^3+2Xv+2=0 .
\end{equation}
Within a few depairing scales of $\mathcal E=\Delta$ the single-particle
functions thus depend on the energy only through $X$ and on the current only
through the factor $1/a$. The two real roots of the cubic merge at $v=1$ and
$X=-3/2$, that is, at $\mathcal E=E_g$. Above it the retarded root is complex,
and the density of states, which is ${\rm Im}(1/v)/a$, rises from zero as a
square root.

Now let
\begin{equation}
  \omega=2E_g+sY,\qquad \mathcal E=s\xi .
\end{equation}
With $E_g\simeq\Delta-\frac32s$, the two energies of a summand are
\begin{gather}
  \mathcal E_1=\Delta+sX_+,\qquad \mathcal E_2=-\Delta-sX_-,\nonumber\\
  X_\pm\coloneqq \frac{Y-3}2\pm\xi .
\end{gather}
One lies near the upper gap edge $E_g$ and the other near the lower one $-E_g$.
Since $\sin\theta$ is even and $\cos\theta$ odd in $\omega_n$, both functions
take the form of Eqs.~\eqref{eq:vdef} and \eqref{eq:cubic}, with the roots
\begin{equation}
  v=v(X_+),\qquad w=v(X_-) ,
\end{equation}
where $w$ is replaced by its complex conjugate for a retarded function. Each
summand is then a power of $a$ times a function of $\xi$ and $Y$.

To count the powers we need $\mathcal S$, $\beta$ and $P$ of
Sec.~\ref{app:kernel}. The first is
\begin{equation}
  \mathcal S=\sin\theta_1+\sin\theta_2=\frac{v+w}{a\,vw} .
\end{equation}
Eliminating $\omega_n$ from $b$ with Eq.~\eqref{eq:static} gives
\begin{equation}
  b=\frac\Delta{\sin\theta}-\frac\Gamma2,\qquad \beta=b_1+b_2\simeq\Delta a\,(v+w) ,
\end{equation}
to leading order in $a$. For $P=\cos(\theta_1+\theta_2)$ the cosines are needed
to the next order. By Eq.~\eqref{eq:AGreal}, $\tilde\Theta$ is odd in the
energy, so it has opposite signs at $\mathcal E_1$ and $\mathcal E_2$. With
$\cos\theta=-i\tilde\Theta\sin\theta$,
\begin{align}
  P&=\sin\theta_1\sin\theta_2\Big[\sqrt{(1-a^2v^2)(1-a^2w^2)}-1\Big]\nonumber\\
  &\simeq-\frac{v^2+w^2}{2vw} ,
\end{align}
so that
\begin{equation}
  1+P\simeq-\frac{(v-w)^2}{2vw} ,
\end{equation}
which is of order one. Equation~\eqref{eq:aDcD} then gives $c_\Delta$ of order
$1/\Delta a$. The summands of $\HH$ and $\VV$ in Eqs.~\eqref{eq:Hsum} and
\eqref{eq:HV} are therefore of the orders
\begin{equation}
  \frac{\mathcal S}{2\Delta}-c_\Delta\sim\frac1{\Delta a},\qquad \mathcal S\,c_\Delta\sim\frac1{\Delta a^2} .
\end{equation}
These forms hold in a window of energies within a few depairing scales of the
gap edges, where
\begin{equation}
  d\mathcal E=s\,d\xi=\Delta a^2\,d\xi .
\end{equation}
The integral for $\HH$ converges within the window. Hence $\HH$ is
$\zeta^{1/3}$ times a function of $Y$ alone, which does not depend on the
current. The integral for $\VV$ is of order one in the window and grows as the
logarithm of its upper limit. It joins the region between $s$ and $\Delta$,
where the functions without current apply, and collects from it the logarithm
$\frac12\ln(\Delta/s)=\frac13\ln(1/\zeta)$. So $\VV$ is this logarithm plus a
function of $Y$. Inserting both into Eq.~\eqref{eq:kernel} with
$\Gamma=\Delta\zeta$,
\begin{equation}
  k_H=\zeta^{2/3}F(Y),\qquad F=-\frac{2\Delta}{\pi\Delta_{00}}\,\frac{\zeta^{1/3}\VV^2}{\HH} ,
\end{equation}
with $\Delta_{00}$ the gap at zero current and zero temperature. This is
Eq.~\eqref{eq:scaling}. The current enters $F$ only through the logarithm in
$\VV$. The corrections are of relative order $\zeta^{1/3}$, which is why the
curves of Fig.~\ref{fig:edge}(b) for different currents do not coincide exactly.

\begin{figure*}[t]
  \centering
  \includegraphics[width=0.92\textwidth]{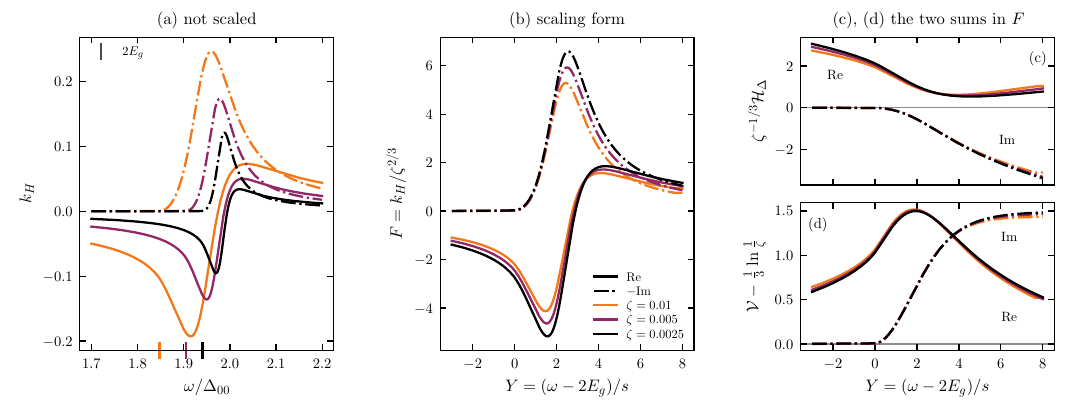}
  \caption{The amplitude kernel for $\zeta=0.01$ (orange), $0.005$
  (purple) and $0.0025$ (black). (a) $k_H$ without scaling. Ticks on the axis,
  the thresholds $2E_g$. (b) The scaling form $F$. (c) $\zeta^{-1/3}\HH$. (d)
  $\VV-\frac13\ln(1/\zeta)$. Solid, real part. Dash-dotted, minus the imaginary
  part in (a) and (b) and the imaginary part in (c) and (d).}
  \label{fig:scalingparts}
\end{figure*}

Figure~\ref{fig:scalingparts} tests how well the scaling form for $k_H$ given above describes the numerical results for the three currents of
Fig.~\ref{fig:edge}(b). Without the scaling, the feature in $k_H$ moves with
the threshold, its height changes by a factor of two, and its width follows $s$.
In the scaling form the extrema lie at the same $Y$ to within about $0.1$, and their
heights differ by 25 percent. The separate Matsubara sums defining $\mathcal{V}$ and $\mathcal{H}_\Delta$ show where this difference comes
from. The three curves of $\VV-\frac13\ln(1/\zeta)$ differ by less than $0.07$,
indicating that $\VV$ can approximately be written as $\frac{1}{3}\ln(1/\zeta) + \upsilon(Y)$ where $\upsilon(Y)$ is independent of the current. The real part of
$\zeta^{-1/3}\HH$ still changes with the current, by about ten percent below the
threshold. This change is the correction of relative order $\zeta^{1/3}$.

The two quasiparticles of a summand have the energies $E_1=\mathcal E_1$
and $E_2=-\mathcal E_2$, which add up to $\omega$. For $Y<0$ no value of $\xi$
puts both quasiparticles above their edges, and $F$ is real. For $Y>0$ both lie
above their edges in a range of $\xi$ of width $Y$, where each density of states
is still small. The absorptive part $-{\rm Im}\,F$ therefore rises from zero
only gradually.

%----------------------------------------------------------------------
\section{CONTROLS}\label{app:control}
\begin{figure*}[t]
  \centering
  \includegraphics[width=0.92\textwidth]{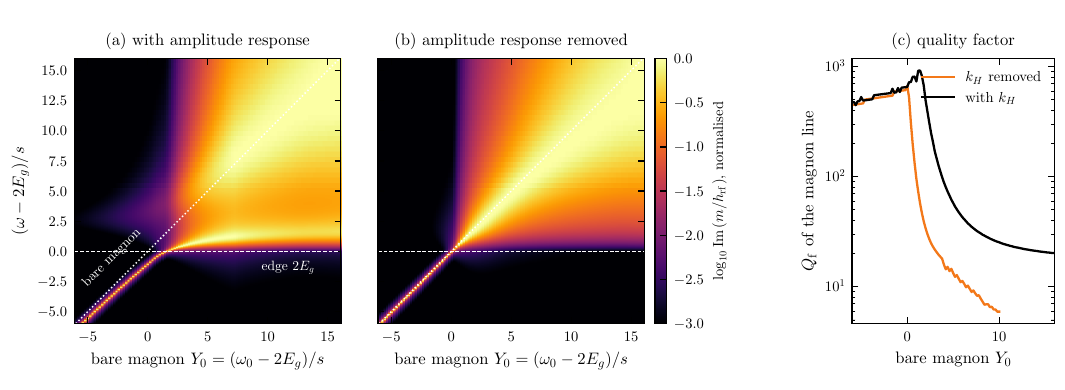}
    \caption{Magnetic absorption Im$(m/h_\text{rf})$ versus the frequency
  $\omega_0$ of the bare magnon, which is varied through the thickness $d_F$ of
  the magnet in Eq.~\eqref{eq:magnon}, at $I_{\rm ref}$, with a uniform dc
  current density. Frequencies are measured
  from the threshold in units of $s$. (a) With the amplitude contribution. (b)
  With $k_H$ removed. Dotted, the bare magnon. Dashed, the threshold. (c)
  Quality factor of the line in each case.}
  \label{fig:pin}
\end{figure*}

\begin{figure*}[t]
  \centering
  \includegraphics[width=0.92\textwidth]{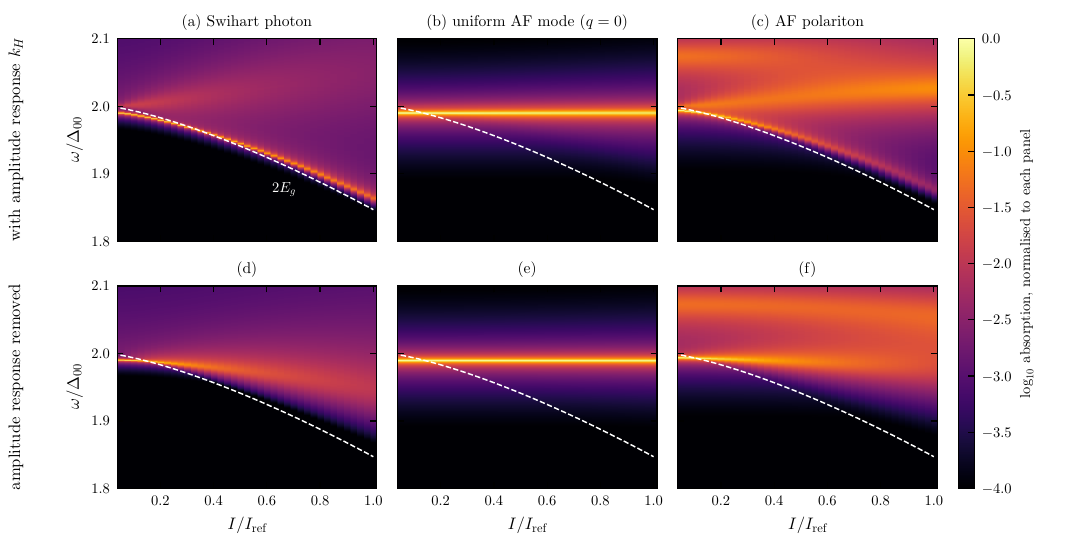}
  \caption{The three modes of Fig.~\ref{fig:modes} with the amplitude
  contribution $k_H$ (top row) and without it (bottom row). Dashed, the pair
  threshold $2E_g$. (a), (d) The photon of the empty structure. (b), (e) The uniform
  mode of the antiferromagnet. (c), (f) The polariton.}
  \label{fig:modesfull}
\end{figure*}

\begin{figure}[t]
  \centering
  \includegraphics[width=\columnwidth]{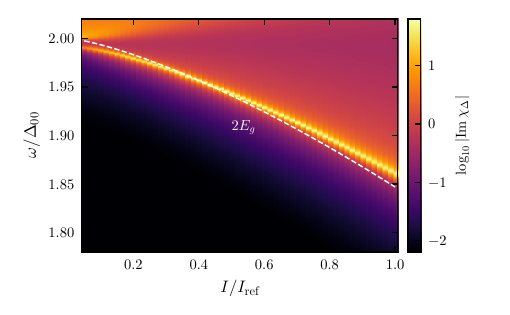}
  \caption{Response $\chi_\Delta$ of the gap amplitude to a source acting
  directly on the gap, for the sweep of Fig.~\ref{fig:sweep} with the full
  kernel. Dashed, the pair threshold $2E_g$.}
  \label{fig:amp}
\end{figure}

This section tests that the line follows the edge because of the gap
amplitude. It first removes the contribution $k_H$ of the amplitude from the
kernel, both for the magnon swept through the threshold at a fixed current and for
the three modes of Fig.~\ref{fig:modes}. Without $k_H$ a line that followed the
edge crosses the threshold and broadens in the continuum. It then derives the
response of the gap to a source that acts on it directly,
Eq.~\eqref{eq:chiDeltaresult}, where the same line appears.

As in the main text, $k_H$ is the contribution of the gap amplitude to the
kernel,
$2E_g$ the pair threshold, $s$ the depairing scale, and $I_{\rm ref}$ the
current at which $\Gamma=0.01\,\Delta_{00}$. A line at $\omega_p$ with full
width $\delta\omega_p$ has the quality factor
$Q_{\rm f}=\omega_p/\delta\omega_p$. The bare magnon is the mode with $k_H$
removed. The mode is coupled to the quasiparticle continuum through the
superconducting screening currents. Its frequency is set by $\Lambda_S(\omega)$,
which depends on the electrode kernel $k(\omega)$
[Eqs.~\eqref{eq:kdef}--\eqref{eq:den}]. Above $2E_g$ the kernel acquires an
imaginary part, ${\rm Im}\,k_\nh\neq0$, because the ac field can break pairs
into two quasiparticles. The screening currents that set the mode frequency can
therefore dissipate, so ${\rm Im}\,\Lambda_S\neq0$ and $\DD$ is complex. The
mode acquires a decay channel into the continuum and broadens once it crosses
$2E_g$. This holds even without $k_H$, since $k_\nh$ already describes
absorption that breaks Cooper pairs into quasiparticles.

Setting $k_H=0$ removes the dynamics of the amplitude and leaves the depairing
and the quasiparticle absorption intact. Figure~\ref{fig:pin} sweeps the bare
magnon through the threshold at a fixed current, by changing the thickness
of the magnet. It maps the magnetic absorption ${\rm Im}\,(m/h_{\rm rf})$ over
the frequency and the position $Y_0$ of the bare magnon, both measured from the
threshold in units of $s$, with and without $k_H$. It also shows the quality
factor of the line. Without $k_H$ the line follows the bare magnon into the
continuum and broadens. With $k_H$ it bends over and stays within one to two
depairing scales of the edge, as Eq.~\eqref{eq:edge} requires. A line without
$k_H$ that is tuned to the frequency of the line with $k_H$ has about the same
quality factor, or a larger one. The narrowness comes from the weak absorption
just above the threshold and not from the amplitude. When the bare magnon
is far above the threshold, the magnon is a broad line in the continuum with or
without $k_H$. A weak feature still remains near the edge in
Fig.~\ref{fig:pin}(a), which is the maximum that the amplitude produces in the
absorption of the superconductor itself~\cite{OI1978}. Its position hardly
depends on the magnet.

Figure~\ref{fig:modesfull} repeats the comparison for the photon and for the
antiferromagnet. Without $k_H$ the photon and the lower polariton cross the edge
and dissolve in the continuum. The uniform antiferromagnetic mode is the same in
both rows. Its frequency depends on the screening only through
$N\chi_\perp$ (of order $10^{-2}$), so its $\nu$ is small, as the main text
explains.

The line that follows the edge also appears in the response of the gap itself.
To see this we add a source $f$ at frequency $\omega$ that acts on the gap
directly, for example a modulation of the pairing interaction. The source
changes the gap through $1/\HH$. Through $\VV$ the change of the gap drives an
ac current, which excites the mode, and the field of the mode acts back on the
gap through $\VV$ again. For a uniform dc current the gap
equation~\eqref{eq:gapeq} becomes
\begin{equation}\label{eq:gapsource}
  \HH\,\delta\Delta=-\Gamma\,\VV\,\qac+f ,
\end{equation}
and we record the response of the gap,
\begin{equation}\label{eq:chiDelta}
  \chi_\Delta\coloneqq \frac{\langle\delta\Delta\rangle}f ,
\end{equation}
with $\langle\delta\Delta\rangle$ the average over the depth of the electrode.
Here $\delta\Delta$ is the change of the gap, $\qac$ the ac momentum in units of
the dc momentum $Q_0$, and $\Gamma$ the pair-breaking rate. The sums $\HH$ and
$\VV$ are those of Eqs.~\eqref{eq:Hsum} and \eqref{eq:HV}. The constant
$K_{00}=-2\pi\Delta_{00}$ normalizes the kernel, and $d_S$ is the thickness of
the electrode.

We consider the upper electrode, since the source term of Eq.~\eqref{eq:gapsource} is
the same in the lower one. The induced gap-amplitude fluctuation contributes to the ac current through a term proportional to the background condensate momentum $Q_0$. Since $Q_0$ has opposite signs in the two electrodes, the source generates oppositely directed ac currents. This matches the current pattern of the electromagnetic mode, allowing the gap source to excite it.

The source thus changes the ac current. By Eq.~\eqref{eq:calJ}, summed over $n$, the
ac current is proportional to
\begin{equation}
  \pi T\sum_n\mathcal J=K_{00}\,k_\nh\,\qac-4\VV\,\delta\Delta ,
\end{equation}
with $k_\nh$ the kernel at fixed gap. Insert $\delta\Delta$ from
Eq.~\eqref{eq:gapsource}. By Eq.~\eqref{eq:kernel} the term with $\qac$
completes the kernel,
\begin{equation}
  \frac{4\Gamma\VV^2}{\HH}=K_{00}\,k_H ,
\end{equation}
so that
\begin{equation}\label{eq:Jsource}
  \pi T\sum_n\mathcal J=K_{00}\,k\,\qac-\frac{4\VV}{\HH}\,f ,
\end{equation}
with $k=k_\nh+k_H$. The first term is the screening current of
Eq.~\eqref{eq:kdef}. The second is driven by the source and does not depend on
the field.

First let there be no magnetic field between the electrodes. As shown in
Sec.~\ref{app:kernel}, the ac momentum is proportional to the electric field. A
momentum that does not depend on depth therefore has a uniform electric field
and, by Faraday's law, no magnetic field. Amp\`ere's law then allows no ac
current, so the right side of Eq.~\eqref{eq:Jsource} vanishes. This fixes the
momentum,
\begin{equation}\label{eq:qf}
  q_f\coloneqq \frac{4\VV}{K_{00}\,k\,\HH}\,f .
\end{equation}
The electrode answers the source with a uniform ac momentum, whose screening
current cancels the ac current of the gap.

Now let the field between the electrodes be $h$. The equations are linear, so
the screening solution of Sec.~\ref{app:em} adds to this one. With $E_f$ the
electric field that belongs to $q_f$,
\begin{equation}
  E(z)=E_f-\iw\,h\,e(z) ,
\end{equation}
where $e(z)$ is the profile of the screening current, Eq.~\eqref{eq:eeq},
computed with the full kernel $k$, and $z$ is measured from the inner face.
There $e(0)=\Lambda_S$, the screening length. The lower electrode has the
opposite field. Equation~\eqref{eq:across} with $m=\chi h$ then gives
\begin{equation}\label{eq:drivenf}
  \DD\,h=\frac{E_f}{\iw} ,
\end{equation}
with $\DD$ the denominator of Eq.~\eqref{eq:den}. The source stands on the right
side, like the magnetic drive in Eq.~\eqref{eq:driven}, so $\chi_\Delta$ has the
same poles as the magnetic response.

Inserting $h$ from Eq.~\eqref{eq:drivenf} into the field,
\begin{equation}
  E(z)=E_f\Big[1-\frac{e(z)}\DD\Big] ,\qquad
  \qac(z)=q_f\Big[1-\frac{e(z)}\DD\Big] .
\end{equation}
The gap equation needs the average of $\qac$ over depth. Integrate
Eq.~\eqref{eq:eeq} from $0$ to $d_S$, with the slopes $-1$ and $0$ of $e$ at the
two faces. For a kernel that does not depend on depth,
\begin{equation}
  \frac k{\lambda_0^2}\int_0^{d_S}e\,dz=1,\qquad
  \langle e\rangle=\frac{\lambda_0^2}{k\,d_S} ,
\end{equation}
with $\lambda_0$ the penetration depth at zero current and zero temperature. The
average of Eq.~\eqref{eq:gapsource} is then
\begin{equation}
  \HH\,\langle\delta\Delta\rangle=-\Gamma\,\VV\,q_f\Big[1-\frac{\lambda_0^2}{k\,d_S\,\DD}\Big]+f .
\end{equation}
By Eq.~\eqref{eq:qf},
\begin{equation}
  \Gamma\,\VV\,q_f=\frac{k_H}k\,f .
\end{equation}
Hence
\begin{equation}\label{eq:chiDeltaresult}
  \chi_\Delta=\frac1\HH\Big[\frac{k_\nh}k+\frac{\lambda_0^2}{d_S\,\DD}\,\frac{k_H}{k^2}\Big] .
\end{equation}
The first term is the response of an electrode by itself. Without dc current
$k_H=0$, and it is $1/\HH$, the response of the amplitude. With dc current the
factor $k_\nh/k$ accounts for the momentum $q_f$, which acts back on the gap.
The second term is the response through the mode. It has the pole of $1/\DD$,
and it is proportional to $k_H$, which couples the gap to the screening current.

Figure~\ref{fig:amp} shows ${\rm Im}\,\chi_\Delta$ of
Eq.~\eqref{eq:chiDeltaresult} for the sweep of Fig.~\ref{fig:sweep}, where the
dc current is uniform and the kernel does not depend on depth. The line that
follows the edge is its strongest feature.

%----------------------------------------------------------------------
\section{DEPTH DEPENDENCE}\label{app:depth}
\begin{figure*}[t]
  \centering
  \includegraphics[width=0.92\textwidth]{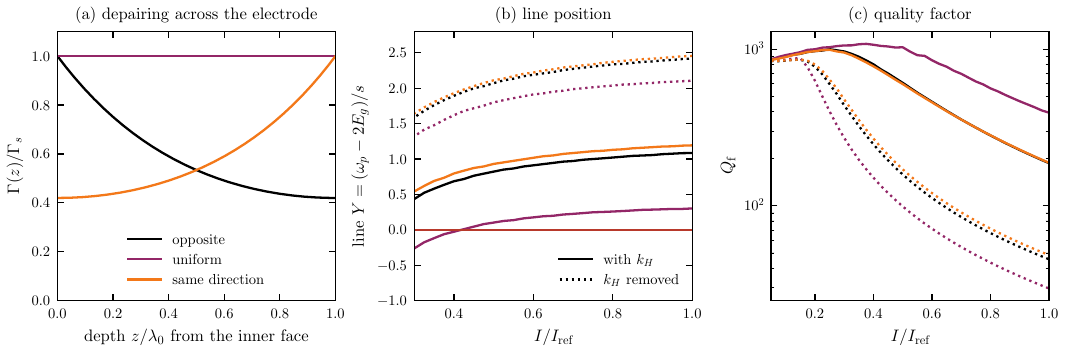}
  \caption{The current sweep of Fig.~\ref{fig:sweep} for three profiles of the
  dc current at $d_S=\lambda_0$. Black, opposite currents in the two electrodes,
  Eq.~\eqref{eq:profile}. Purple, a uniform current density. Orange, currents in
  the same direction, a check that holds only for a narrow device. (a)
  Pair-breaking rate across the electrode, relative to its largest value
    $\Gamma_s$. (b) Position of the line relative to the lowest local threshold
  in the electrode, in units of the depairing scale there. Solid, with $k_H$. Dotted,
  $k_H$ removed. Red, the threshold.
  (c) Quality factor.}
  \label{fig:depth}
\end{figure*}

This section tests whether the edge tracking survives when the dc current is
screened and the local threshold varies with depth. We solve the mode problem with a
local pair-breaking rate $\Gamma(z)$ and compare it with the uniform current of
the main text. The electrodes have thickness $d_S$. In each electrode $z$
is the depth below its inner face, the face that borders the enclosed layer. It
runs from $z=0$ at the inner face to $z=d_S$ at the outer face. The ac
screening current has the profile $e(z)$ of Eq.~\eqref{eq:eeq}, with $\lambda_0$
the penetration depth at zero current and zero temperature. The kernel is
$k=k_\nh+k_H$, with $k_H$ the contribution of the gap amplitude.

Opposite dc currents in the two electrodes leave a static magnetic field between
them and none outside. In a London electrode the dc current density obeys the
same equation as the ac screening current, Eq.~\eqref{eq:eeq} with $k=1$, so the
dc momentum has the profile of Eq.~\eqref{eq:eprofile} with
$\kappa=1/\lambda_0$. The pair-breaking rate is proportional to the square of
the momentum,
\begin{equation}\label{eq:profile}
  \Gamma(z)=\Gamma_s\,\frac{\cosh^2[(d_S-z)/\lambda_0]}{\cosh^2(d_S/\lambda_0)} ,
\end{equation}
with $\Gamma_s$ its value at the inner face, where it is largest. The dc and the
ac currents share one path. By Eq.~\eqref{eq:dLam} the mode weighs each depth
with $e(z)^2$, which has the same profile.

The kernel of Sec.~\ref{app:kernel} was derived for a state that is
uniform in depth. Here the dc momentum varies with depth on the scale
$\lambda_0$, and the Usadel equation consequently acquires a gradient term $D\partial_z(g\partial_zg)$ in depth. This
section leaves the term out, which is the limit of a coherence length
$\sqrt{D/\Delta_{00}}$ much shorter than $\lambda_0$, with $D$ the diffusion
constant and $\Delta_{00}$ the gap at zero current. The electrode is then
locally uniform. At each depth the amplitude is driven by the field there and
produces ac current there, and each slice of the electrode screens with the
kernel of Eq.~\eqref{eq:kernel} at the local $\Gamma(z)$. We divide each
electrode into sixty sublayers of equal thickness, each with the kernel at its
own $\Gamma$, and solve Eq.~\eqref{eq:eeq} across them.
Section~\ref{app:finiteq} determines the consequences of keeping the gradient term. For coherence lengths of
$0.08\lambda_0$ and $0.15\lambda_0$ the electrode then has a single threshold
above the local one of the inner face, and the line is sharper than in the
local model.

Figure~\ref{fig:depth} compares this profile with the uniform current for
$d_S=\lambda_0$. Here the spectral gap $E_g$, the depairing scale $s$ and the
reference current $I_{\rm ref}$ refer to the inner face, with
$\Gamma_s=0.01\,\Delta_{00}$ at $I_{\rm ref}$. 
Since $\Gamma=DQ_0^2/2$ and $I\propto Q_0$, the current is
$I/I_{\rm ref}=\sqrt{\Gamma_s/0.01\,\Delta_{00}}$, where we neglect the change of
the superfluid density for weak pair breaking. The quality factor $Q_{\rm f}$ is
the frequency of the line over its full width. With the screened profile only
the region near the inner face is depaired at the face value, while the
screening field reaches through the whole electrode. The line is held about one
depairing scale above the local threshold of the inner face and covers about
three fifths of its displacement. Its quality factor at $I_{\rm ref}$ is four times that of the line
without $k_H$. The line is held further from the edge and is broader than for
the uniform current, but it follows the edge in the same way.

For thinner electrodes the profile matters less. At $d_S=0.5\,\lambda_0$, with
the magnet made thicker so that the magnon starts at the same frequency, the
line covers four fifths of the displacement of the threshold and is held half a
depairing scale above it. Its quality factor at $I_{\rm ref}$ is fifteen times
that of the line without $k_H$.

Figure~\ref{fig:depth} also shows dc currents that flow in the same direction in
the two electrodes, as a check of the weighting by $e(z)^2$. Their field lies
outside the stack, and their profile is the mirror image of
Eq.~\eqref{eq:profile},
\begin{equation}
  \Gamma(z)=\Gamma_s\,\frac{\cosh^2(z/\lambda_0)}{\cosh^2(d_S/\lambda_0)} ,
\end{equation}
now with $\Gamma_s$ the value at the outer face, where it is largest. Again
$\Gamma_s=0.01\,\Delta_{00}$ at $I_{\rm ref}$. The curve is measured from the
threshold of the outer face, which is then the lowest in the electrode. The
inner layers, which carry the weight, are now the least depaired and have the
highest threshold. At $I_{\rm ref}$ the line sits $1.2$ depairing scales above
the threshold of the outer face and $0.3$ below that of the inner face, which it
follows almost one to one. The inner layers pull the line without absorbing, and
only the weakly weighted outer layers absorb. The line is as narrow as for
opposite currents.

The calculation takes the dc current to be uniform across the width of the
device, along $y$. For opposite currents this holds in a wide device, because
their field stays between the electrodes. For currents in the same direction it
holds only in a narrow device, so the comparison of equal and opposite currents done in this section does not describe a wide strip. Their
field lies outside the stack, and the two electrodes carry them like a single
strip of thickness $2d_S$, whose Pearl length is
$\lambda_0^2/d_S$~\cite{Pearl1964}. A strip much wider than its Pearl length
does not carry a uniform current. The current piles up towards the side
edges~\cite{LO1971}. The pair-breaking rate then varies across the width, causing a spread in the local quasiparticle thresholds $2E_g(y)$. If this spread becomes comparable to or larger than the depairing scale $s$, the sharp threshold structure underlying the resonance tracking can be washed out.

\section{FINITE WAVE VECTOR AND COHERENCE LENGTH}\label{app:finiteq}

The kernel of Sec.~\ref{app:kernel} belongs to a state that does not vary in
space. However, a finite-$q$ mode such as the photon varies as $e^{iqx}$ along the current, and the screening
current generally varies with the depth $z$. This section shows what these variations
change in our predicted effect. It starts from the response without a wave vector, where charge-density and superconducting phase response decouple. Along the layers ($x$-direction), we find that the change in the kernel is negligible. Across the depth ($z$-direction), the change is also
negligible for a uniform current. For the screened current of
Sec.~\ref{app:depth}, however, the gradient in the Green function $g$ causes spatial coupling between regions with different pair-breaking strengths and raises the quasiparticle threshold while leaving the resonance frequency nearly unchanged. The line then lies closer to the threshold and is sharper than in the
local model.

\subsection{Charge and phase without a wave vector}
Section~\ref{app:kernel} writes $\delta g$ with components along $\tau_3$ and
$\tau_1$ only. A general $\delta g$ also has components along $\tau_0$ and
$\tau_2$, associated with charge-density response and response of the superconducting phase, respectively. We show first
that they vanish without a wave vector.

The static functions $g_1$ and $g_2$ contain only $\tau_3$ and $\tau_1$. In
Eqs.~\eqref{eq:dXi} and \eqref{eq:linear} every matrix stands alone or between
two such factors, as in $\tau_3\delta g\tau_3$ and $g_1\delta\Xi g_2$. Two such factors
turn a combination of $\tau_3$ and $\tau_1$ into another one. The same holds for
$\tau_0$ and $\tau_2$,
\begin{align}
  g_1\tau_0g_2&=P_-\tau_0-iU_-\tau_2,\nonumber\\
  g_1\tau_2g_2&=iU_-\tau_0-P_-\tau_2 ,
\end{align}
with
\begin{equation}
  P_-\coloneqq\cos(\theta_1-\theta_2),\qquad U_-\coloneqq\sin(\theta_1-\theta_2) .
\end{equation}
The linearised equation therefore separates into two. The first contains the
components of $\delta g$ along $\tau_3$ and $\tau_1$ and is the one solved in
Sec.~\ref{app:kernel}. The second contains the components along $\tau_0$ and
$\tau_2$.

The second equation is driven by the terms of $\delta\Xi$ along $\tau_0$ and
$\tau_2$. The ac momentum and the change of the gap amplitude give none. We choose a gauge in which the gap remains real also under the ac perturbation, so that $\delta\Xi$ contains no term along $\tau_2$. The phase response is then represented through the electromagnetic potentials. A term along $\tau_0$ is a scalar potential. We write
$\delta\Phi$ for its change, which adds $i\delta\Phi\tau_0$ to $\delta\Xi$. Let
$c_2$ be the component of $\delta g$ along $\tau_2$. The steps of
Sec.~\ref{app:kernel} then give
\begin{equation}
  c_2=-\frac{U_-}{\beta+\Gamma P_-}\delta\Phi .
\end{equation}
The change of the gap along $\tau_2$ is the sum of Eq.~\eqref{eq:dgap} with
$c_2$ in place of $c$. The gap stays real, so this sum vanishes,
\begin{equation}
  \pi T\sum_n\frac{U_-}{\beta+\Gamma P_-}\delta\Phi=0 .
\end{equation}
On the Matsubara axis $\theta$ falls as $\omega_n$ rises and $\beta$ exceeds
$\Gamma$, so every term of the sum has the sign of $-\Omega$. A numerical
evaluation finds the continued sum nonzero at real frequencies as well, for $Y$
between $-2$ and $6$ at the largest current of the sweep and at a third of it. Thus, throughout the frequency and current range considered, $\delta\Phi=0$, and the charge and phase components of $\delta g$ along $\tau_0$ and
$\tau_2$ vanish.
Up to a factor, the same sum is the change of the charge density per
$\delta\Phi$, so the condition also states that a field without a wave vector
moves no charge.

\subsection{Wave vector along the current}
For the photon the gap change, the ac momentum and $\delta g$ all vary as
$e^{iqx}$, along the dc momentum $Q_0$. The gradient term of the Usadel
equation, with $D$ the diffusion constant, then adds terms with $Dq^2$ and terms
with $qQ_0$ to Eq.~\eqref{eq:linear}. The terms with $Dq^2$ add this quantity to
$\beta$. Alone, they give
\begin{equation}\label{eq:cDq}
  c_\Delta=\frac{1+P}{\beta+Dq^2+\Gamma P} .
\end{equation}
Near the threshold, $\beta$ is of the order of $\Delta a$
(Sec.~\ref{app:edgeF}). Therefore, these terms are important only if $Dq^2$ is
comparable to $\Delta a$, up to a logarithm of $\zeta$.

The terms with $qQ_0$ contain the dc momentum once, with one factor of
$\tau_3$. The pair-breaking term contains the dc momentum twice. Therefore, the
terms with $qQ_0$ make the components of $\delta g$ along $\tau_3$ and $\tau_1$
into sources for the components along $\tau_0$ and $\tau_2$. As a result, the
charge density and the phase of the gap respond to the field. These terms act back only
at second order. Therefore, their effect is even in $q$.

The field of the photon inside the electrode is transverse. It decays with
the depth $z$ as $e^{-\kappa z}$. As in Sec.~\ref{app:em},
\begin{equation}
  \kappa=\frac{\sqrt k}{\lambda_0} ,
\end{equation}
where $\lambda_0$ is the penetration depth at zero current. The vector potential
then has the components $A_x$ and
\begin{equation}
  A_z=\frac{iq}{\kappa}A_x .
\end{equation}
The ratio of $q$ to $\kappa$ enters the result through $A_z$.

We linearised the Usadel equation, Eq.~\eqref{eq:usadelgrad}, about the
uniform state and solved it for this vector potential with all four components of
$\delta g$. The change $\delta g$ varies in space as the field does, so the
gradient acts on it as
\begin{equation}
  \hat\partial_x\delta g=iq\delta g+\frac i2[Q_0\tau_3,\delta g],\qquad \hat\partial_z\delta g=-\kappa\delta g .
\end{equation}
We work in the transverse gauge, in which the ac response generally allows for a phase variation of the superconducting gap. Its phase responds through the terms
with $qQ_0$. The phase of the gap and the scalar potential add terms along
$\tau_2$ and $\tau_0$ to $\omega_n\tau_3+\Delta\tau_1$ in the commutator. The
gap equations give the amplitude and the phase of the gap, and charge neutrality
gives the scalar potential. At finite $q$, charge neutrality is a separate condition.
Without a wave vector, it follows from the gap equation along $\tau_2$. With
these conditions (gap self-consistency and charge neutrality), the ac current obeys the continuity equation.

Relative to the kernel with $Dq^2$ alone, the terms with $qQ_0$ change the
kernel by
\begin{equation}
  \frac{\delta k}{k}=-C_q\frac{q^2}{\kappa^2} ,
\end{equation}
which defines the coefficient $C_q$. With this $\kappa$,
\begin{equation}
  \delta k=-C_q(q\lambda_0)^2 .
\end{equation}
We evaluated $C_q$ for coherence lengths
\begin{equation}
  \xi_0\coloneqq\sqrt{\frac D{\Delta_{00}}}
\end{equation}
up to $0.15\lambda_0$, where $\Delta_{00}$ is the gap at zero current. At the
largest current of the sweep, $|C_q|$ is smaller than $|k|$ for $Y$ between $-1$
and $5$. Its maximum is $0.50$ near $Y=2$. At half of that current, $|C_q|$ is
half as large.

To estimate the correction for the photon mode of Fig.~\ref{fig:modes}(a), we determine its wave vector from the electromagnetic dispersion relation, Eq.~\eqref{eq:qfix}. We take the permittivity of the enclosed layer to be $\varepsilon=10\varepsilon_0$, where $\varepsilon_0$ is the
vacuum permittivity. Equation~\eqref{eq:qfix} then gives
$q\lambda_0=2.6\times10^{-3}$. Because $|C_q|$ is smaller than $|k|$, the kernel
changes by less than $10^{-5}$ of its value. The diffusion terms with $Dq^2$ are
negligible as well with regard to the kernel correction. For $\xi_0$ as large as $\lambda_0$, the value of $Dq^2$ is
$7\times10^{-6}\Delta_{00}$. As a numerical robustness check, increasing $Dq^2$ by more than a factor of 400 shifts the photon resonance by no more than $0.025s$.

\subsection{Variation across the depth}
Across the depth of the electrode, the gradient is perpendicular to the dc momentum.
Therefore, the terms with $qQ_0$ have no counterpart. As a result, the
components of $\delta g$ along $\tau_0$ and $\tau_2$ remain without a source.
The gradient replaces $Dq^2$ in Eq.~\eqref{eq:cDq} by $-D\partial_z^2$, which
acts on every component of $\delta g$. An insulating face passes no
quasiparticle current, so $\delta g$ has zero slope at both faces of the
electrode.

For a uniform current, the static state does not depend on $z$. The
cosines $\cos(q_mz)$, with wave vectors $q_m$ across the depth, then solve the linearised equation exactly. With $d_S$ the
thickness of the electrode,
\begin{equation}
  q_m\coloneqq\frac{m\pi}{d_S},\qquad \kappa_m\coloneqq\frac{\sqrt{k(\omega,Dq_m^2)}}{\lambda_0},
\end{equation}
where $m=0,1,2,\dots$ and $k(\omega,Dq^2)$ is the kernel with $c_\Delta$ of
Eq.~\eqref{eq:cDq}. We expand the vector potential in the same cosines. The
magnetic field $h_y$ has unit value at the inner face and is zero at the outer face. The screening length is
\begin{equation}
  \Lambda_S=\frac1{d_S\kappa_0^2}+\sum_{m\ge1}\frac2{d_S(q_m^2+\kappa_m^2)} .
\end{equation}
For $\kappa_m=\kappa_0$ the sum is $\coth(\kappa_0d_S)/\kappa_0$, which is the local result,
Eq.~\eqref{eq:euniform}.

The difference from the local result is
\begin{equation}
  \Lambda_S-\frac{\coth\kappa_0d_S}{\kappa_0}=\frac2{d_S}\sum_{m\ge1}\frac{\kappa_0^2-\kappa_m^2}{(q_m^2+\kappa_m^2)(q_m^2+\kappa_0^2)}.
\end{equation}
The terms of this sum fall as $q_m^{-4}$. For $d_S=\lambda_0$ already $q_1^2$
exceeds $|\kappa_0^2|$ by an order of magnitude. We evaluated the sum for the magnon of
Fig.~\ref{fig:sweep} and the three modes of Fig.~\ref{fig:modes}, with $\xi_0$
up to $0.3\lambda_0$. The lines move by not more than $0.008s$. Their quality
factors change by not more than four percent.

We now add the gradient across the depth, which Sec.~\ref{app:depth} leaves
out. With the screened profile of Eq.~\eqref{eq:profile}, the static state also
varies with the depth. Its pairing angle $\theta$, with
$g=\cos\theta\tau_3+\sin\theta\tau_1$, obeys
\begin{equation}
  \frac D2\theta''-\omega_n\sin\theta+\Delta\cos\theta-\Gamma(z)\sin\theta\cos\theta=0 .
\end{equation}
The angle has zero slope at both faces. The gap equation fixes the gap
$\Delta(z)$ at every depth. We keep the profile $\Gamma(z)$ of
Eq.~\eqref{eq:profile}. 
We solved the equation for $\theta$ and the linearised equation with the
gradient, together with the gap equation and the Maxwell equation in depth. For
$\xi_0\to0$ the calculation reproduces the local model of Sec.~\ref{app:depth}.
Figure~\ref{fig:finiteq} compares the current sweep for the magnon mode with that of Sec.~\ref{app:depth} for
$d_S=\lambda_0$. Here the spectral gap $E_g$, the depairing scale $s$ and the
reference current $I_{\rm ref}$ are the values at the inner face.

Over a coherence length, the inner face is coupled to deeper layers, where
the pair breaking is weaker. Therefore, the threshold of the electrode lies
above the local threshold of the inner face. Over the sweep, the difference is
$0.46s$ to $0.55s$ for $\xi_0=0.08\lambda_0$ and $0.67s$ to $0.76s$ for
$\xi_0=0.15\lambda_0$.

We take the threshold of the electrode from the density of states. It is
twice the energy at which the density of states first exceeds one percent of
its normal value at some depth. We computed the density of states with a
broadening of $10^{-6}\Delta_{00}$. For a uniform current, this definition
gives the local threshold to within $0.01s$. A level of three percent moves the
threshold by less than $0.01s$.

The line keeps its frequency to within $0.07s$. Therefore, for
$\xi_0=0.08\lambda_0$ and currents from $I_{\rm ref}/2$ to $I_{\rm ref}$, the
line lies $0.34s$ to $0.64s$ above the threshold of the electrode. In the local
model the distance is $0.82s$ to $1.09s$.

The spatial coupling also reduces absorption near the quasiparticle threshold. In the local model, each depth contributes independently to the electromagnetic response, with a threshold $2E_g(z)$ determined by its local pair-breaking rate. Absorption therefore begins at the lowest of these thresholds, corresponding to the strongly depaired inner face. Including the spatial-gradient term couples regions with different pair-breaking strengths and raises the electrode's quasiparticle threshold. Consequently, absorption is suppressed at frequencies between the local threshold of the inner face and the higher threshold of the spatially coupled electrode.

At the frequency of the line, $\mathrm{Im}\Lambda_S$ is lower than in the
local model for currents from $I_{\rm ref}/2$ up. The decrease is 25 to 38
percent for $\xi_0=0.08\lambda_0$ and 51 to 61 percent for
$\xi_0=0.15\lambda_0$. Over these currents, the quality factor of the line rises
by about 30 percent for $\xi_0=0.08\lambda_0$ and by 60 to 77 percent for
$\xi_0=0.15\lambda_0$. At the smallest current it rises by five percent.

Without $k_H$, the line lies far above the threshold. Its quality factor
then changes by less than four percent. At $I_{\rm ref}$ the line with $k_H$
is then five times sharper than the line without $k_H$ for
$\xi_0=0.08\lambda_0$, and seven times sharper for $\xi_0=0.15\lambda_0$. In the
local model it is four times sharper.

For the opposite-current geometry with $d_S=\lambda_0$ and the coherence lengths considered here, including spatial gradients increases the predicted quality factor relative to the local model of Sec.~\ref{app:depth}. Thus, within this parameter range, the local model underestimates rather than exaggerates the resonance sharpening.

%----------------------------------------------------------------------
\section{DEVICE}\label{app:device}
The calculations for the ferromagnet use a dirty low-gap superconductor with gap
$\Delta_{00}/2\pi=10$\,GHz at zero current and zero temperature, and penetration
depth $\lambda_0$ of about $0.9\,\mu$m, values within the range found in titanium
films~\cite{Marian2025}. The electrodes have thickness $d_S=\lambda_0$. The
magnet is of the Co--Fe type. Its magnetisation $\mu_0M_s\approx2.4$\,T, that of
Co$_{25}$Fe$_{75}$~\cite{Flacke2019}, gives
$\omega_M=\gamma\mu_0M_s=6.7\,\Delta_{00}$. It has the intrinsic damping
$\alpha=5\times10^{-4}$ measured in Ref.~\cite{Schoen2016} and sits in zero
applied field. Its thickness is $d_F=0.37\,\lambda_0$, and an insulating gap of
$0.05\,\lambda_0$ separates it from each electrode, so that the inner faces of
the electrodes are $2d$ apart with $d=0.24\,\lambda_0$. The temperature is zero.
The other two devices of Fig.~\ref{fig:edge} have electrodes of thickness
$\lambda_0/2$, or a magnet with $\omega_M=4.5\,\Delta_{00}$. In
Figs.~\ref{fig:edge} and \ref{fig:pin} the thickness of the magnet is varied,
with the insulating gaps held fixed, to move the bare magnon.

The antiferromagnet of Fig.~\ref{fig:modes} has the static transverse
susceptibility $\chi_\perp=0.015$, a damping that replaces $\omega_A^2-\omega^2$
by $\omega_A^2-\omega^2-2i\alpha\omega_A\omega$ with the same
$\alpha=5\times10^{-4}$, and $d_F=2d=\lambda_0$. The electrodes are the same.
Each line starts at $1.99\,\Delta_{00}$. The photon of panel (a) has the
frequency $\omega_{\rm ph}=1.99\,\Delta_{00}$ of Eq.~\eqref{eq:photon} at the
smallest current. The uniform mode of panel (b) has the resonance frequency
$\omega_A=1.987\,\Delta_{00}$ and $q=0$. The polariton of panel (c) has
$\omega_A=\omega_{\rm ph}=2.035\,\Delta_{00}$, which puts its lower branch at
$1.99\,\Delta_{00}$ and its upper branch in the continuum.

The requirements below follow from Eq.~\eqref{eq:edge} and the model behind it.
The mode must owe its frequency to the superconductor. The frequency of
the zero-field magnon, $\sqrt N\,\omega_M$ with $N$ the field factor of
Eq.~\eqref{eq:magnon}, is at most a few tens of GHz even for the largest
magnetisations, so the pair threshold must lie at a few tens of GHz as well.
This calls for a low-gap
superconductor and a magnet with a large magnetisation and low damping. A photon
or a polariton can be matched to a larger gap through its wave vector.

The threshold must be sharp compared with the depairing scale $s$. A spread of
the gap or of the dc current density that smears the threshold by more than
about half of $s$ removes the window between the pull and the absorption. 
The temperature must not be close to the critical temperature, so that
thermal quasiparticles add little absorption below the threshold. In addition,
few states may lie below the edge. Such states mainly broaden the line, while its
position hardly changes. Insulating gaps keep a gapless metallic magnet from
doing that at the inner face, where the mode is most sensitive.

For a finite device, the $q=0$ screening currents require suitable return paths, which may be provided by superconducting connections between the electrodes. In an open
stack with insulating gaps the gaps connect to the field-free outside, $h$
vanishes between the electrodes, and the superconductor has no effect on the
magnon~\cite{Silaev2022}. In experiments, a single insulating layer between a
metallic magnet and one electrode already suppresses the superconducting shift
of the resonance~\cite{Popadiuk2026}. Joining the electrodes around the ends of
the magnet restores the flux balance. The device is then a closed
superconducting loop with the magnet in its hole, separated from the loop by the
insulating gaps. A metallic magnet must also be split into insulated layers, or
its eddy currents damp the magnon.

Opposite currents keep their field between the electrodes and are uniform across
the width. Currents in the same direction pile up towards the side edges and
smear the threshold (Sec.~\ref{app:depth}). In the closed loop a dc current in
opposite directions circulates and follows the path of the ac screening current.
It is set by flux trapped in the loop or by a static field along its axis, which
is the $y$ direction. A structure with an open end, which suits the photon and the
polariton, can instead be fed in series, in along one electrode and out along
the other. In the closed loop a link joins the two contacts of such a feed. The
current through the electrodes is then set by the ratio of the inductance of the
link to that of the loop.

The circulating dc current generates a static magnetic field along $y$, which tends to tilt the ferromagnetic magnetisation away from its assumed equilibrium direction along $x$. Without an applied field or in-plane anisotropy, the static transverse susceptibility diverges at $\omega_H=0$, so even a weak dc field can produce a large tilt. We therefore consider an easy-axis anisotropy along $x$ corresponding to a field of $10\,\mathrm{mT}$, which limits the tilt to a few degrees.

This anisotropy also introduces an intrinsic restoring force and thus reduces the sensitivity of the magnon frequency to superconducting screening. As derived in Sec.~\ref{app:em}, the sensitivity $\nu$ is reduced by the factor
\begin{equation}
  r=\frac{N\omega_M}{\omega_H+N\omega_M} .
\end{equation}
For the chosen anisotropy, $\omega_H=0.028\Delta_{00}$ and one obtains $r=0.95$, corresponding to a reduction of only $5\%$. 
By contrast, the stiffness of the antiferromagnet makes the corresponding
factor smaller than $\chi_\perp$, which is of order $10^{-2}$.

To verify that the required anisotropy does not significantly affect the predicted tracking, we repeated the current sweeps with this field, reducing the magnetic thickness by $6\%$ to maintain the bare magnon frequency. At $I_{\rm ref}$, the resonance shifts upward by only $0.03s$, both for uniform current and for the screened profile of Sec.~\ref{app:depth}. The quality factor decreases by $11\%$ and approximately $5\%$, respectively. Thus, the anisotropy needed to stabilise the magnetisation has only a modest effect on the resonance tracking.

\ifsupplementonly
\bibliographystyle{apsrev4-2} \bibliography{refs}
\fi

\end{document}